\documentclass[aps,pre,twocolumn,superscriptaddress,nofootinbib,10pt]{revtex4-2}

\usepackage{amsmath,amssymb}
\usepackage{graphicx}
\usepackage{bm}
\usepackage{hyperref}
\usepackage{color}
\usepackage{subcaption}
\begin{document}

\title{Drift-Wave Turbulence in Strongly Coupled Dusty Plasma}

\author{Sandesh Darjee}
 \email{sandeshdarjee444@gmail.com}
\author{Rupak Mukherjee}
 \email{rmukherjee@cus.ac.in}
\affiliation{Department of Physics, Sikkim University, Gangtok, Sikkim, India}
\author{Akanksha Gupta}
 \email{akanksha@manit.ac.in}
\affiliation{Department of Physics, Maulana Azad National Institute of Technology (MANIT), Bhopal-462003, India}

\date{\today}

\begin{abstract}
Viscoelasticity gives a fluid a finite memory of its deformation and can modify
coherent structures and turbulent fluctuations. Such memory is relevant to
strongly coupled dusty plasmas, where the Generalized Hydrodynamic (GHD) model
describes it through a Maxwell relaxation time $\tau_m$. Screened vortices, which
arise when the potential vorticity $\xi=\omega-\lambda^{2}\phi$ replaces the
vorticity, have so far been studied only in memoryless fluids. Here we study screening and memory together in a strongly coupled dusty
plasma. We solve the two-dimensional GHD equations with
the screening term by a pseudo-spectral method, validated against the Burgers
and Navier--Stokes equations, and we vary $\tau_m$ and $\lambda$. Without
screening, increasing $\tau_m$ turns smooth vortices into vortices with spiral
arms and then into a flow dominated by radiating transverse shear waves, with
phase speed. A linear stability analysis of a sheared
equilibrium traces these waves to a memory-induced elastic instability that is
distinct from inertial instabilities and does not need a large Reynolds number.
When screening is added, the memory-driven pattern of $\xi$ survives, while
the energy falls by orders of magnitude, as a simple estimate predicts, and the
energy spectrum steepens. For $\tau_m\gtrsim5$ the structure functions oscillate
even when screening is negligible, so oscillations alone cannot be taken as a sign
of vortex order once memory is present. These results show how memory and screening shape turbulence in strongly coupled
dusty plasmas, and they may also apply to other complex fluids with a finite
stress-memory time.
\end{abstract}


\maketitle

\section{Introduction}
Turbulence in two dimensions behaves very differently from turbulence in three dimensions\cite{landau}. In a 2D flow, both the energy and the enstrophy (the mean squared vorticity) are conserved by the nonlinear term. As a result, energy moves towards large scales, while enstrophy moves towards small scales \cite{frisch1996}. A direct consequence is that 2D turbulence tends to organise itself: small,random eddies merge into larger, long-lived vortices\cite{chakraborty2007}. Flows of this type are found in thin fluid layers, in magnetised plasmas \cite{krommes2002} and in the atmosphere and oceans, which is why the 2D Navier--Stokes vorticity equation is the standard starting point for studying them\cite{drazin}.
A simple but important change to this picture is to add a screening length. In the drift-wave (Hasegawa--Mima) model\cite{hasegawa1977}, the fluid carries the potential vorticity $\xi=\omega-\lambda^{2}\phi$ instead of the plain vorticity $\omega$\cite{kukharkin1995}. The parameter $\lambda$ is the inverse of a characteristic length $\rho_s\sim 1/\lambda$, known as the deformation radius, or the ion Larmor radius in plasma. Its effect is to screen each vortex: the velocity field around a vortex no longer spreads far, but dies out over a distance of about $\rho_s$. A vortex then mostly feels only its close neighbours. For $\lambda=0$ there is no screening and the ordinary Navier--Stokes equation is recovered.
\\[1em]
\\[1em]
\\[1em]
Kukharkin, Orszag and Yakhot\cite{kukharkin1995} showed that this screening has a strong effect on the turbulent state. In ordinary 2D turbulence, a few isolated vortices appear among a sea of small eddies. When $\lambda$ is large, the
screening blocks the energy on its way to large scales, so the energy accumulates near the wave number $k\sim\lambda$. Many compact vortices form instead of a few, and because each one is screened, they are less mobile and stay close to where they are. They settle into a regular, crystal-like arrangement, which the authors called a `vortex quasicrystal'. Increasing $\lambda$ also makes the energy spectrum steeper. We refer to such vortices as 'screened vortices'.
The fluid in that model is Newtonian, meaning that its stress depends only on the present rate of deformation. Many real media are not like this. Polymer solutions, gels, biological fluids such as mucus and synovial fluid, and strongly coupled dusty plasmas are viscoelastic: they behave partly like a
liquid and partly like an elastic solid, so they remember how they have been deformed in the recent past\cite{ashwin, Gupta2022}. The simplest description of this memory is the Maxwell model, in which the stress relaxes over a time $\tau_m$\cite{sanat, Gupta_POP2014}. The Generalized Hydrodynamic (GHD) model\cite{Diaw2015} builds this memory into the equations of motion for strongly coupled dusty plasma\cite{shear_MD, Aka}. When $\tau_m=0$ the fluid has no memory and Navier--Stokes is recovered. When $\tau_m$ is large, the fluid stores elastic stress, and a vortex cannot simply decay. It sheds transverse shear (TS) waves, which travel outward at the speed
$\sqrt{\eta/\tau_m}$ and bend the vortex into spiral arms\cite{Mukherjee_2019, Gupta_CtPP2019}. We refer to the effect of $\tau_m$ as {memory}.
\\[1em]
Screening and memory therefore act on a vortex in nearly opposite ways. Screening keeps a vortex local: it confines its influence to a short distance and favours a still, ordered pattern. Memory makes a vortex active: it radiates
waves that travel far across the flow and can disturb the neighbouring vortices\cite{Choudhary_2025, Gupta_POP2018}. Each effect has been studied on its own. Screened vortices have been studied in memoryless fluids, and memory has been studied in fluids with no screening, mostly for isolated vortices, vortex pairs and vortex patches. The natural question is what happens when both are present: does memory destroy the order of the screened vortices, does screening trap the waves, or do
the two combine into something new?
\\[1em]
\\[1em]
Two separate lines of work lead to this study. In the first, screening is added to 2D turbulence. In a memoryless fluid, a finite screening length ($\rho_s\sim1/\lambda$) shields the inverse energy cascade, makes the energy spectrum steeper, and produces compact screened vortices that arrange themselves into a regular, crystal-like pattern. The signature of that order is that the structure functions oscillate with $r$ and do not decay at large $r$. In the second line, memory is added to the fluid. In the GHD
model, memory produces transverse shear waves, spiral arms around vortices and more efficient mixing, and it has been followed in vortex patches, vortex pairs, merging vortices and, in some cases, turbulent flow\cite{guptaviscoelastic}. In these memory studies the fluid has no screening length. As far as we know, no earlier study has examined screened vortices in a fluid with memory. Three questions remain open. First, it is not known whether the waves emitted by a vortex with memory destroy the order of the screened vortices, or whether screening, which limits how far a vortex acts, confines the waves and keeps the vortices in place. Second, it is not known how memory changes the steepening of the energy spectrum with $\lambda$ and the shielding of the inverse cascade. Third, the meaning of oscillating structure functions becomes unclear. In a memoryless fluid they point to spatial order of the vortices, but with memory the shear waves themselves can also produce oscillations, so the two causes have to be told apart.
This paper addresses these gaps. We solve the GHD equations with the screening term and vary the memory time $\tau_m$ and the screening parameter $\lambda$ systematically. Using vorticity fields, energy spectra and structure functions,we ask how memory changes the formation, shape and order of screened vortices and how the screened state in turn changes the effect of memory. We also give a
linear stability analysis that explains where the waves come from.
\\[1em]
\section{GOVERNING EQUATIONS}
\label{sec:ghd}
We consider a 2D incompressible flow with stream function $\phi$ and velocity
\begin{equation}
  \mathbf{v}=(v_x,v_y)=\left(-\frac{\partial\phi}{\partial y},\;
  \frac{\partial\phi}{\partial x}\right),
  \qquad
  \omega=\nabla\times\mathbf{v}=\nabla^{2}\phi .
  \label{eq:vel}
\end{equation}
The screening length $\rho_s\sim1/\lambda$ is introduced through the potential
(generalised) vorticity, in the manner of the drift-wave (Hasegawa--Mima)
model~[\cite{kukharkin1995}],
\begin{equation}
  \xi=\nabla^{2}\phi-\lambda^{2}\phi=\omega-\lambda^{2}\phi ,
  \qquad
  \label{eq:pv}
\end{equation}
The coupled potential-vorticity and stress-memory system is
\begin{align}
  \frac{\partial\xi}{\partial t}+(\mathbf{v}\cdot\nabla)\,\xi
  &= \frac{\partial\psi_y}{\partial x}-\frac{\partial\psi_x}{\partial y}+F,
  \label{eq:ghd1}\\[6pt]
  \frac{\partial\psi_x}{\partial t}+(\mathbf{v}\cdot\nabla)\psi_x
  &= \frac{\eta}{\tau_m}\nabla^{2}v_x-\frac{\psi_x}{\tau_m},
  \label{eq:ghd2}\\[6pt]
  \frac{\partial\psi_y}{\partial t}+(\mathbf{v}\cdot\nabla)\psi_y
  &= \frac{\eta}{\tau_m}\nabla^{2}v_y-\frac{\psi_y}{\tau_m}.
  \label{eq:ghd3}
\end{align}
Written out, Eq.~(\ref{eq:ghd1}) is
\[
\frac{\partial}{\partial t}
\left(\nabla^{2}\phi-\lambda^{2}\phi\right)
+\mathbf{v}\cdot\nabla
\left(\nabla^{2}\phi-\lambda^{2}\phi\right)
=
\frac{\partial\psi_y}{\partial x}
-\frac{\partial\psi_x}{\partial y}
+F
\]
Here $\boldsymbol\psi=(\psi_x,\psi_y)$ is the vector stress-memory field that
stores the deformation history of the fluid, $\eta$ is the kinematic viscosity,
$\tau_m$ is the Maxwell memory relaxation time, and $F$ is an external forcing
that injects energy into a narrow band of Fourier modes, $4\le|\mathbf{k}|\le6$,
to sustain a statistically steady turbulent state. For an incompressible flow
$\nabla^{2}\mathbf{v}=-\nabla\times\boldsymbol\omega$, with
$\boldsymbol\omega=\omega\hat{\mathbf z}$. The velocity is obtained from $\xi$
through $\hat\phi=-\hat\xi/(k^{2}+\lambda^{2})$. Since
$(\mathbf{v}\cdot\nabla)\phi=0$, advecting $\xi$ is the same as advecting
$\omega$. The term $\partial_x\psi_y-\partial_y\psi_x$ is an elastic source that
is absent in a Newtonian fluid, and $-\boldsymbol\psi/\tau_m$ describes the decay
of the stored elastic stress over the time $\tau_m$. The fields shown in the
figures are $\xi$, which equals the vorticity $\omega$ when $\lambda=0$.

The model contains the known cases as limits. For $\lambda=0$ it is the
original GHD system. For $\tau_m\to0$ the stress relaxes to
$\boldsymbol\psi=\eta\nabla^{2}\mathbf{v}$, so the elastic source becomes the
ordinary viscous term $\eta\nabla^{2}\omega$ and Eq.~(\ref{eq:ghd1}) reduces to
the screened Navier--Stokes model of Kukharkin \textit{et al.}~[\cite{kukharkin1995}]. For
$\lambda=0$ and $\tau_m\to0$ together it reduces to the Navier--Stokes
vorticity equation.

\section{THEORY}
\label{sec:theory}
Without forcing, dissipation and memory, Eq.~(\ref{eq:ghd1}) has two quadratic
invariants, as in the Navier--Stokes case: the energy
$W=W_{\rm kin}+W_\lambda$ and the potential enstrophy $U=U_f+U_\lambda$,
\begin{align}
  W &= \frac{1}{L^{2}}\int\!\big[(\nabla\phi)^{2}+\lambda^{2}\phi^{2}\big]\,dx\,dy
     =\sum_{\mathbf k}(k^{2}+\lambda^{2})\,|\hat\phi_{\mathbf k}|^{2},
  \label{eq:W}\\
  U &= \frac{1}{L^{2}}\int\!\big[(\nabla^{2}\phi)^{2}+\lambda^{2}(\nabla\phi)^{2}\big]\,dx\,dy
     =\sum_{\mathbf k}k^{2}(k^{2}+\lambda^{2})\,|\hat\phi_{\mathbf k}|^{2}.
  \label{eq:U}
\end{align}
The two terms of $W$ are the kinetic energy $W_{\rm kin}$ and the ``internal''
energy $W_\lambda$, and those of $U$ are the fluid enstrophy $U_f$ and the
``internal'' enstrophy $U_\lambda$. Statistical arguments predict a dual cascade
as in Navier--Stokes turbulence, an inverse cascade of $W$ and a direct cascade
of $U$ [\cite{kukharkin1995}]. For $k\gg\lambda$ we have $W\simeq W_{\rm kin}$, which gives the
usual spectra $E(k)\propto k^{-5/3}$ for the inverse and $k^{-3}$ for the direct
cascade. For $k\ll\lambda$ the energy is dominated by $W_\lambda$ and dimensional
analysis gives the steeper spectra $E(k)\propto k^{-11/3}$ and $k^{-5}$
[\cite{kukharkin1995}]. A steep spectrum makes it harder for small, short-lived vortices to form.
With memory, the elastic source in Eq.~(\ref{eq:ghd1}) lets the flow exchange
energy with the stress field, so $W$ and $U$ are no longer conserved separately.
The spectra above are therefore the memoryless reference.
\label{sec:linear}
Memory also changes the stability of a shear flow. Linearising
Eqs.~(\ref{eq:ghd1})--(\ref{eq:ghd2})--(\ref{eq:ghd3}) about a sheared equilibrium
$\mathbf{v}_0=v_{y0}(x)\hat{\mathbf y}$ and eliminating the stress and pressure
perturbations gives, in the strongly coupled limit $\bar\omega\tau_m\gg1$, the
dispersion relation
\begin{equation}
  \bar\omega\,\bar\omega\,\tau_m = \eta k^2 - \frac{i\,k_x k_y\,\eta\, v_0'}{\bar\omega},
  \label{eq:disp}
\end{equation}
where $\bar\omega=\omega-k_yv_0(x)$ is the Doppler-shifted frequency,
$k^{2}=k_x^{2}+k_y^{2}$ and $v_0'=dv_0/dx$ is the local shear rate. The right-hand
side is a competition between viscous damping, which always stabilises, and an
elastic term proportional to the shear, which can destabilise. The left-hand
side, which carries the memory effect, vanishes when $\tau_m=0$. The instability
is therefore purely memory-driven and persists even at vanishing Reynolds number,
unlike the inertial instabilities of Newtonian shear flow. Beyond threshold it
saturates into propagating transverse shear waves of phase speed
\begin{equation}
  v_p=\sqrt{\eta/\tau_m},
  \label{eq:vp}
\end{equation}
so that larger memory times give slower, more persistent waves, and larger
viscosities give faster, more strongly damped waves, a scaling verified for GHD
vortex patches by Dharodi {\it et. al}\cite{dharodi2014}.

\section{SIMULATION DETAILS}
\label{sec:numerics}
Equations~(\ref{eq:ghd1})-(\ref{eq:ghd2})-(\ref{eq:ghd3}) are solved with a pseudo-spectral
method on a doubly periodic square domain of size $2\pi\times2\pi$ with $512^{2}$
grid points, using the FFTW library\cite{frigo2005}. Derivatives are taken exactly in Fourier
space, the nonlinear terms are formed in physical space\cite{rupak2019_2}, and aliasing is removed
with the 2/3 rule\cite{mukherjee2019thesis}. Time stepping uses the second-order Adams--Bashforth scheme\cite{rupak2019_1}
with $\Delta t=0.001$ up to $t=40$, and the relaxation term $-\boldsymbol\psi/\tau_m$
is applied after each step as the factor $\exp(-\Delta t/\tau_m)$. No
hyperviscosity is used, and dissipation enters through $\eta$. The forcing has
unit amplitude and a random phase in every mode of the band $4\le|\mathbf{k}|\le6$ \cite{mukherjee2018}.
The solver was checked against the Burgers equation and the Navier--Stokes limit.
The parameters of each run are given in the figure captions.

We use three diagnostics. The total energy is $E(t)=\tfrac12\langle v_x^{2}+v_y^{2}\rangle$
{normalisation used for the plots}, and $E(k)$ is the energy spectrum
averaged over $t\in[0,40]$. Order is probed with the even-order structure
functions of the potential vorticity increments, as in the memoryless screened
problem [\cite{kukharkin1995}],
\begin{equation}
  S_{2n}(r)=\big\langle\,[\xi(\mathbf{x}+\mathbf{r})-\xi(\mathbf{x})]^{2n}\big\rangle ,
  \label{eq:sf}
\end{equation}
with $\mathbf r=r\hat{\mathbf x}$ or $r\hat{\mathbf y}$, averaged over space and
time and normalised to its maximum.
\\[1em]
\section{Results}
\label{sec:results}

We present the results in the order of the physical question they answer.
Section~\ref{sec:fields} shows the potential vorticity $\xi$ in real space:
first screening alone, then memory alone, then the two together.
Section~\ref{sec:sf} gives the structure functions, which measure how the
statistics of $\xi$ depend on the separation $r$, and Sec.~\ref{sec:energy} gives
the energy and the energy spectrum. In every case we start from the known limit
and then add the new ingredient, so that each change can be traced to one cause.

\subsection{Potential vorticity fields}
\label{sec:fields}

\subsubsection{Screened vortices without memory}
\label{sec:res_screen}
\begin{figure*}[t]
\centering
\includegraphics[width=2.2\columnwidth]{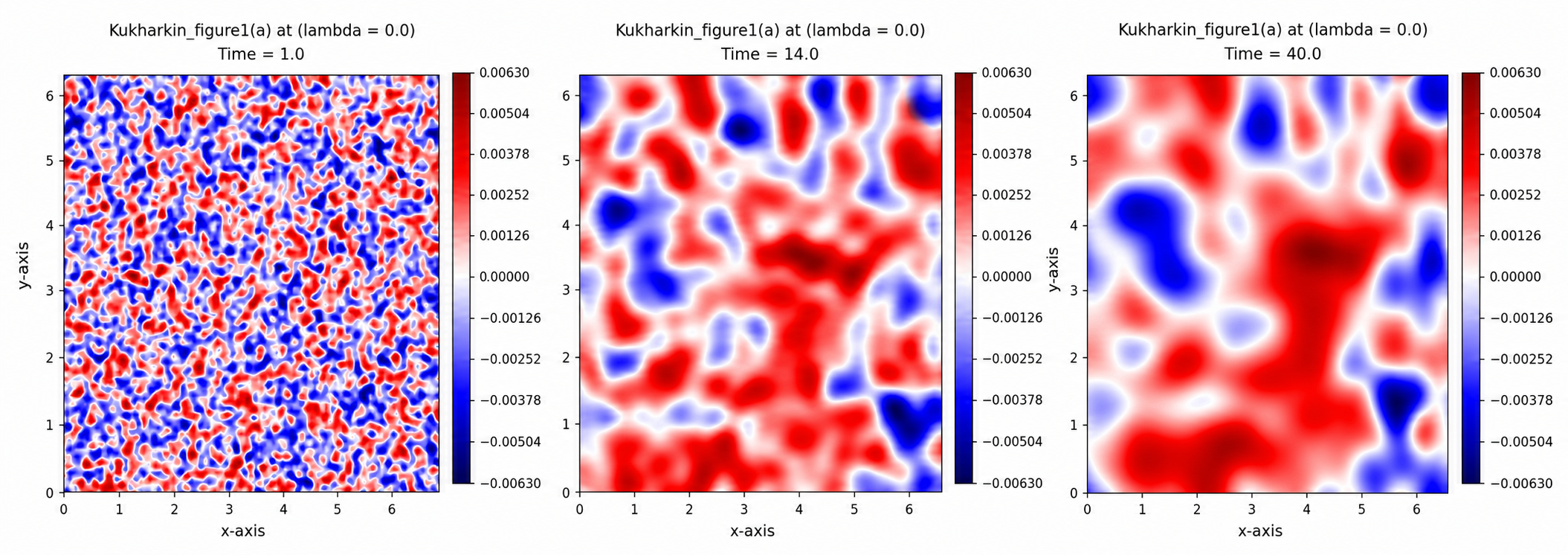}\\
\vspace{0.3cm}
\includegraphics[width=2.2\columnwidth]{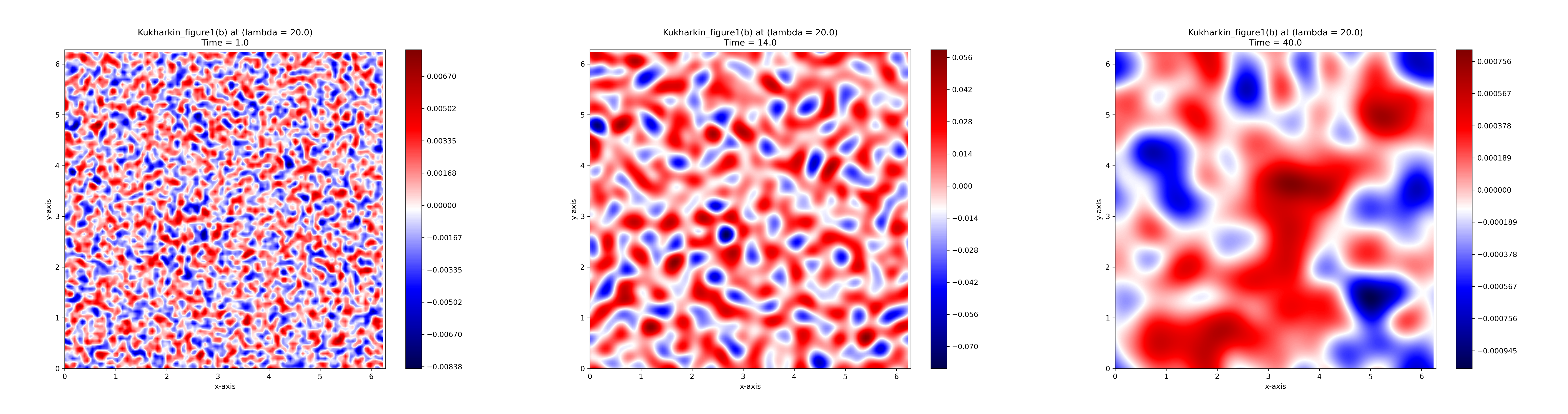}\\
\vspace{0.3cm}
\includegraphics[width=2.2\columnwidth]{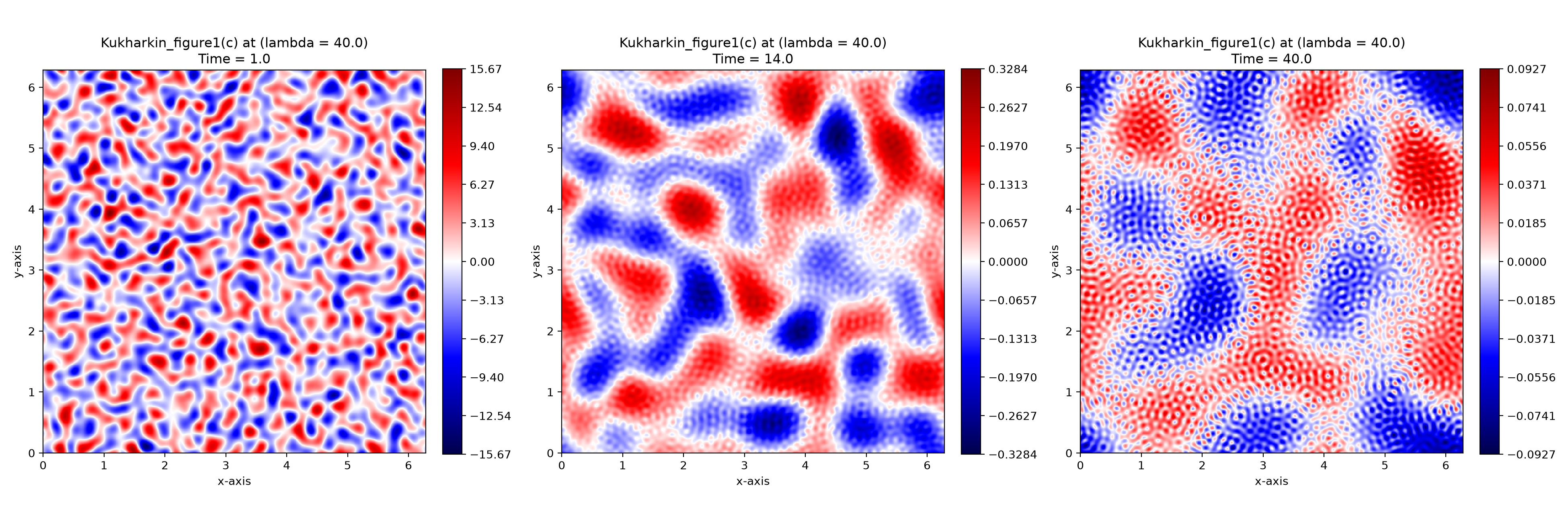}
\caption{Vorticity field evolution for the Kukharkin potential-vorticity model with $\lambda = 0, 20$ and $40$ ($\eta=0.005$, $\Delta t=0.001$), starting from random noise.}
\label{fig:kukharkin}
\end{figure*}

We first switch memory off ($\tau_m=0$) and vary only $\lambda$. This is the
screened Navier--Stokes model of Kukharkin [\cite{kukharkin1995}], and it
serves as the reference for everything that follows. Figure~\ref{fig:kukharkin}
shows $\xi$ for $\lambda=0$, 20 and 40 at three times: $t=1$, when the field is
still close to the initial noise, $t=14$, and $t=40$, the end of the run. For
$\lambda=0$ (top row) there is no screening. The field is a mixture of vortices
of both signs with a wide range of sizes, and the vortices are connected by
long filaments. As $\lambda$ is increased (middle and bottom rows) the field
changes. The vortices become more compact, their number grows, and the long
filaments become shorter because each vortex now influences only a distance of
about $\rho_s\sim1/\lambda$. At the largest $\lambda$ the field at late times
is made of many separate vortices of similar size {look again at the
$t=40$ panels of rows 2 and 3 and describe what you see}. This is the behaviour
reported by Kukharkin \textit{et al.}, and reproducing it with our own solver
shows that the screening term is implemented correctly.

\subsubsection{Memory without screening}
\label{sec:res_memory}
\begin{figure*}[t]
\centering
\includegraphics[width=2.0\columnwidth]{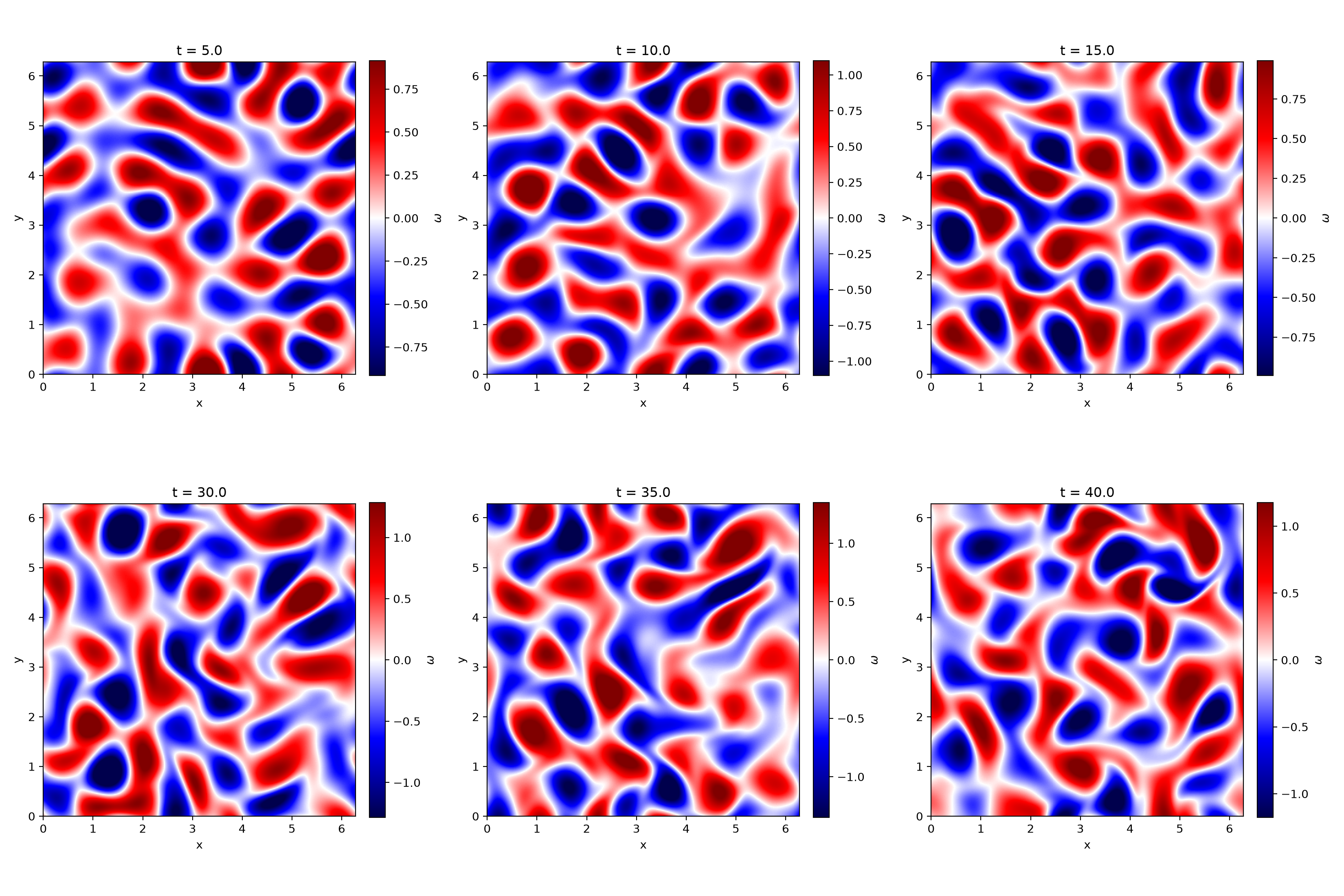}
\caption{GHD vorticity field at $\tau_m = 0.001$ ($\lambda=0$, $\eta=0.005$, $\Delta t=0.001$): onset of spiral-arm structure.}
\label{fig:ghd1}
\end{figure*}

\begin{figure*}[t]
\centering
\includegraphics[width=2.0\columnwidth]{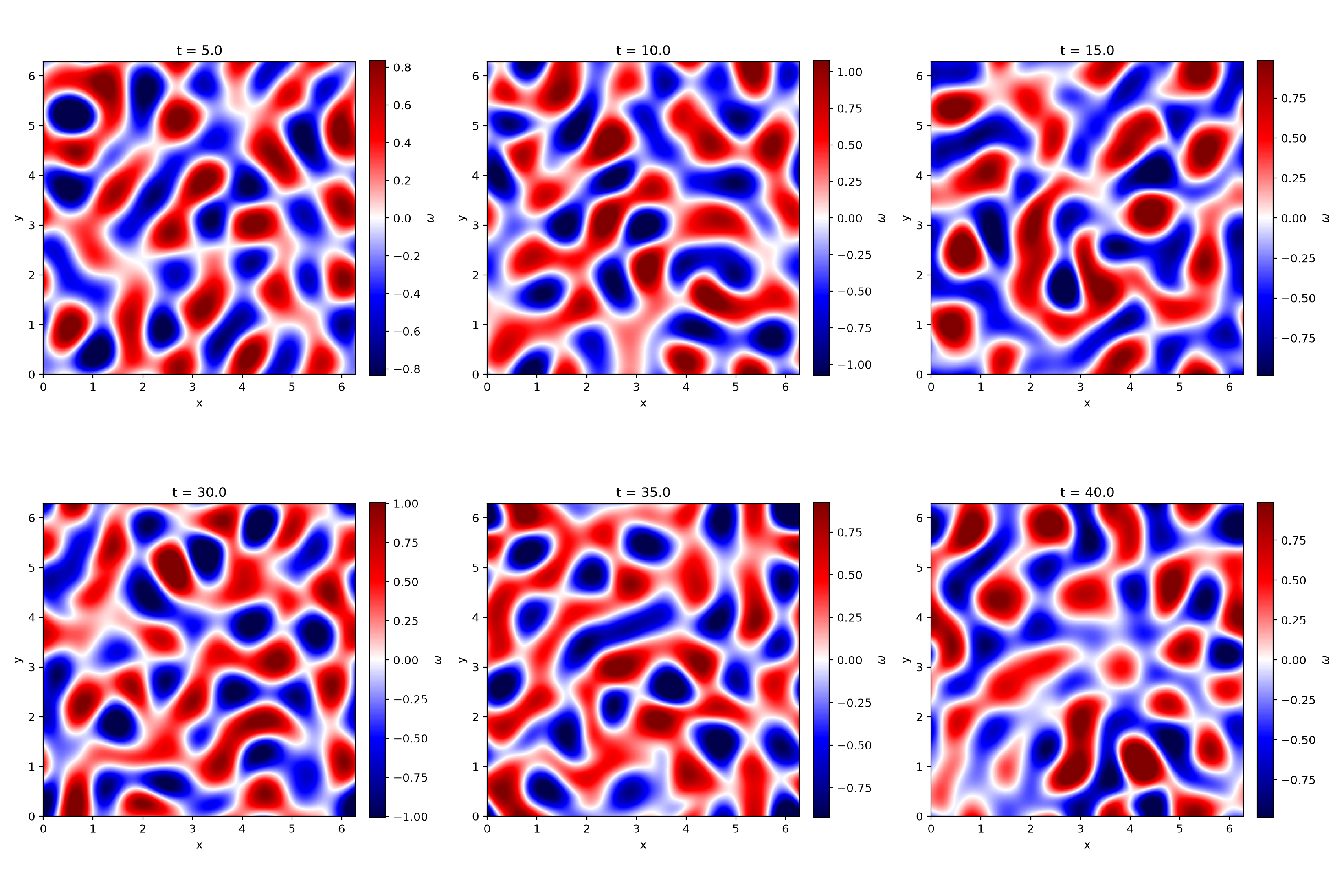}
\caption{GHD vorticity field at $\tau_m = 0.1$ ($\lambda=0$, $\eta=0.005$, $\Delta t=0.001$): coexistence of coherent vortices and radiating transverse shear waves.}
\label{fig:ghd2}
\end{figure*}

\begin{figure*}[t]
\centering
\includegraphics[width=2.0\columnwidth]{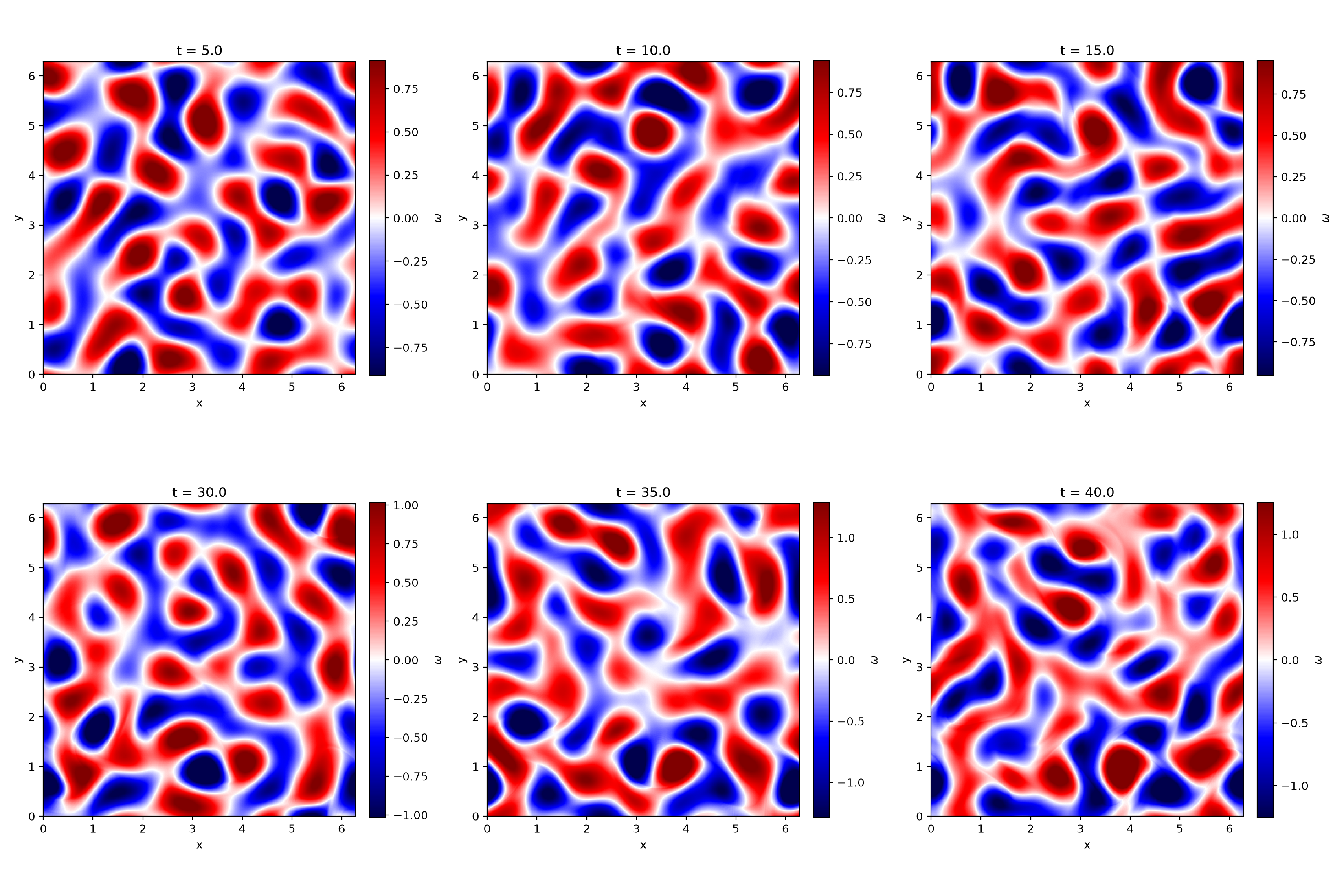}
\caption{GHD vorticity field at $\tau_m = 1.5$ ($\lambda=0$, $\eta=0.005$, $\Delta t=0.001$): wave-dominated regime.}
\label{fig:ghd3}
\end{figure*}

\begin{figure*}[t]
\centering
\includegraphics[width=2.0\columnwidth]{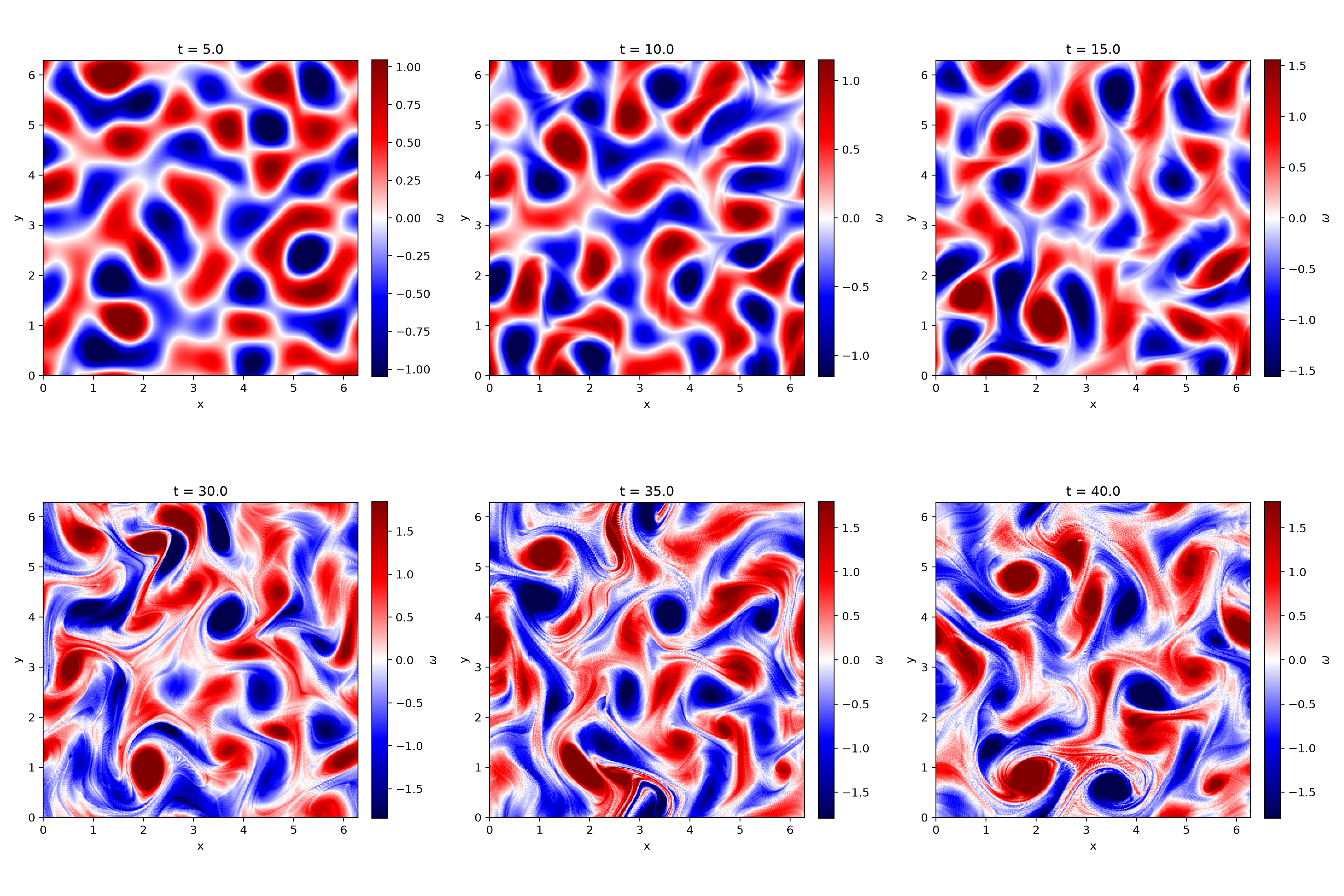}
\caption{GHD vorticity field at $\tau_m = 5.0$ ($\lambda=0$, $\eta=0.005$, $\Delta t=0.001$): wave-dominated regime.}
\label{fig:ghd4}
\end{figure*}

\begin{figure*}[t]
\centering
\includegraphics[width=2.0\columnwidth]{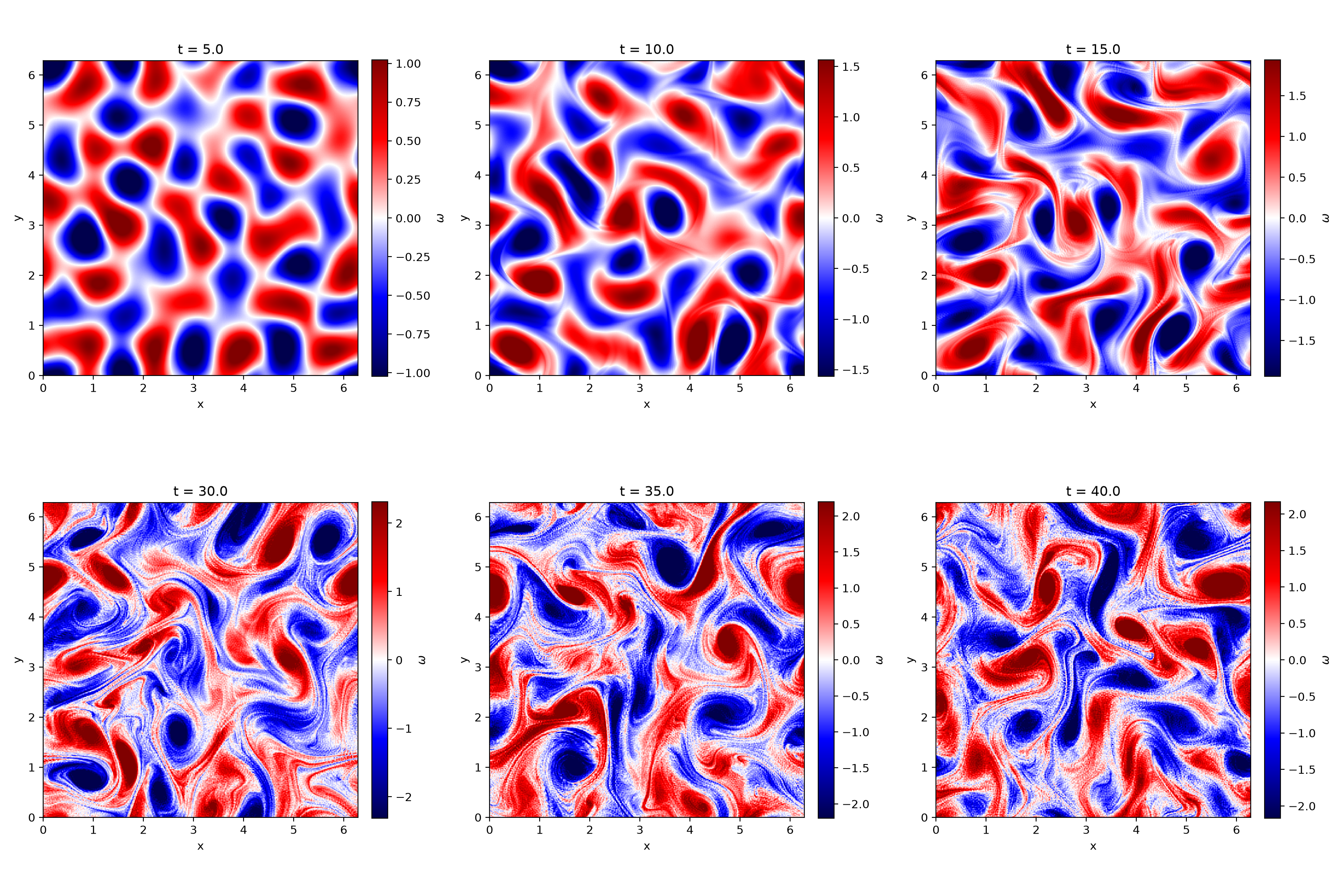}
\caption{GHD vorticity field at $\tau_m = 10.0$ ($\lambda=0$, $\eta=0.005$, $\Delta t=0.001$): wave-dominated regime.}
\label{fig:ghd5}
\end{figure*}

We now put $\lambda=0$ and increase the memory time $\tau_m$ from the
Newtonian value, at the low viscosity $\eta=0.005$
(Figs.~\ref{fig:ghd1}--\ref{fig:ghd2}--\ref{fig:ghd3}--\ref{fig:ghd4}--\ref{fig:ghd5}). The transverse shear wave speed
$\sqrt{\eta/\tau_m}$ decreases as $\tau_m$ grows, and the elastic source in
Eq.~(\ref{eq:ghd1}) becomes more important. Each figure shows $\xi$ at
$t=5$--40.

\textit{$\tau_m=10^{-3}$.} The field is smooth and still close to the
Navier--Stokes one, but faint spiral arms already appear around the vortices
(Fig.~\ref{fig:ghd1}). Even a very short memory therefore leaves a visible
mark: the vortex is no longer a round blob but has a twisted edge. This is the
direct effect of the elastic source $\partial_x\psi_y-\partial_y\psi_x$.

\textit{$\tau_m=0.1$.} The spiral arms are now clear and transverse shear waves
radiate from the vortex cores (Fig.~\ref{fig:ghd2}). The vortices are still
recognisable, and the waves travel between them. This is the regime in which
vortices and waves exist side by side.

\textit{$\tau_m=1.5$.} A dense web of wave fronts fills the box
(Fig.~\ref{fig:ghd3}). The original vortices are embedded in the web and are
reshaped by it. The flow is dominated by waves rather than by vortices.

\textit{$\tau_m=5$ and $10$.} Thin filaments of vorticity wrap around the
vortices, and the network of filaments is denser for the larger $\tau_m$
(Figs.~\ref{fig:ghd4} and~\ref{fig:ghd5}) {check against the
$t=30$--40 panels}. A vortex that would decay quietly in a Newtonian fluid
keeps shedding waves for the whole run.

Taken together, the sequence shows a gradual change from vortex dominated, to
a mixture of vortices and waves, to wave dominated flow as $\tau_m$ increases.



\subsubsection{Screening together with memory}
\label{sec:res_both}
\begin{figure*}[t]
\centering
\includegraphics[height=10cm, width=2.0\columnwidth]{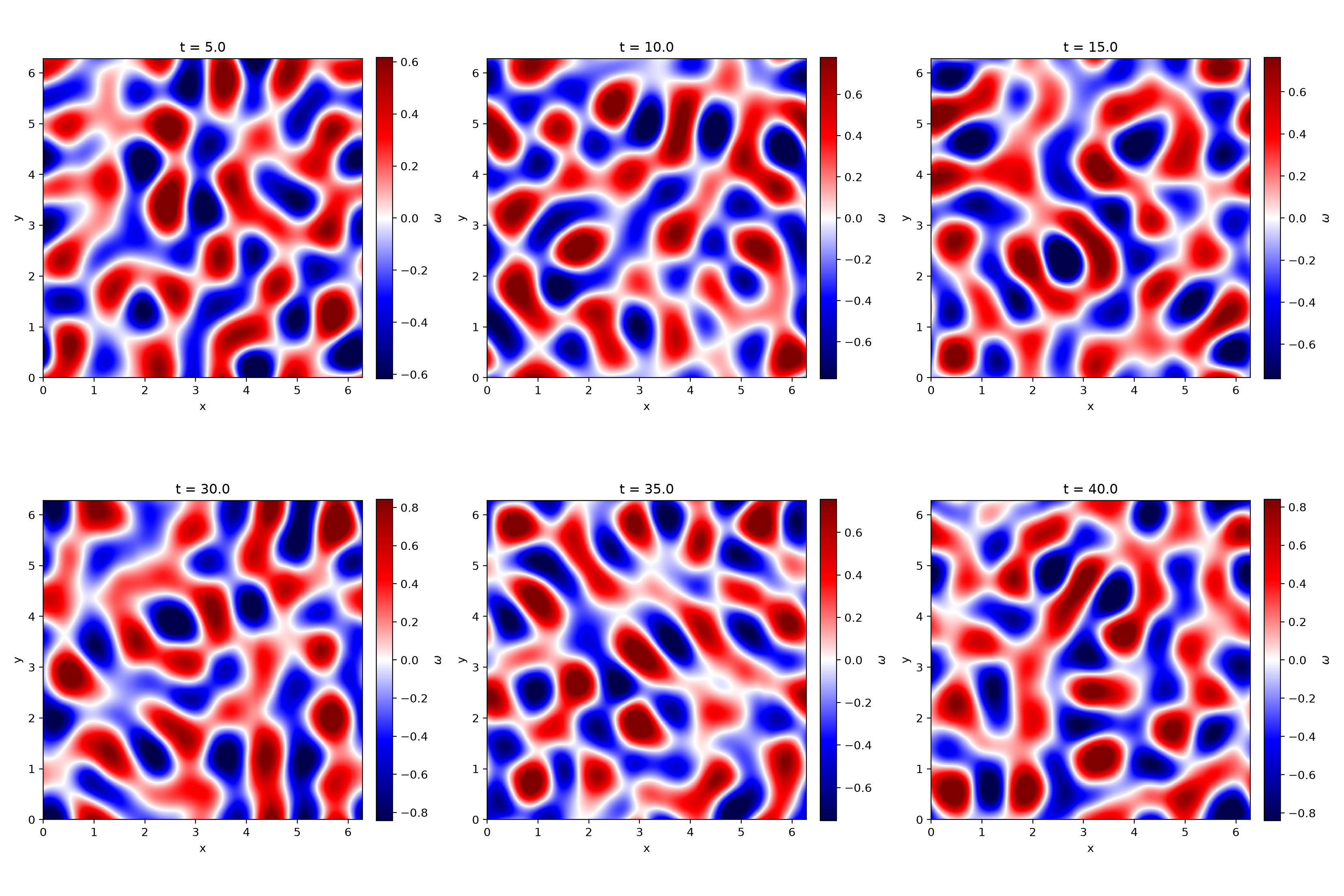}
\caption{GHD vorticity field at $\tau_m = 5.0$ ($\lambda=0$, $\eta=5.0$, $\Delta t=0.001$).}
\label{fig:ghd6}
\end{figure*}

\begin{figure*}[t]
\centering
\includegraphics[height=10cm, width=2.0\columnwidth]{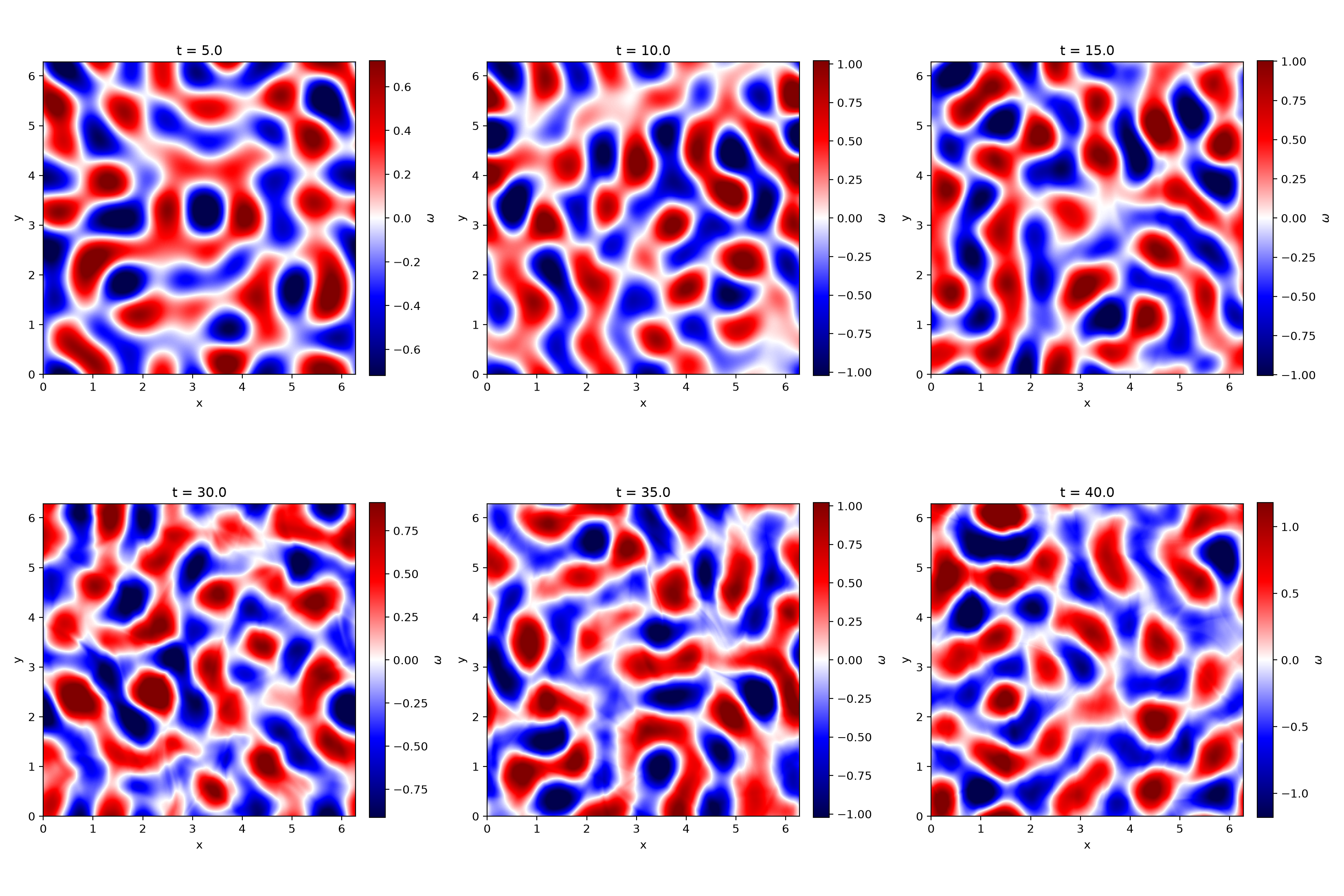}
\caption{GHD vorticity field at $\tau_m = 10.0$ ($\lambda=0$, $\eta=5.0$, $\Delta t=0.001$).}
\label{fig:ghd7}
\end{figure*}

Now both effects act together. These runs use the larger viscosity
$\eta=5.0$, which keeps the fields smooth, and compare $\lambda=0$, 10 and 40
at $\tau_m=5$, and  $\tau_m=10$
(Figs.~\ref{fig:ghd6}--\ref{fig:ghd7}).

\textit{Without screening} (Figs.~\ref{fig:ghd6} and~\ref{fig:ghd7}). The field
is made of smooth cells of alternating sign whose size is close to the forcing
scale $2\pi/k_f$. The amplitude of $\xi$ is about 0.6--0.8 at $\tau_m=5$ and
about 1.0--1.2 at $\tau_m=10$ {read from the colour bars}, so a longer
memory gives a stronger field.

\begin{figure*}[t]
\centering
\includegraphics[height=10cm, width=2.0\columnwidth]{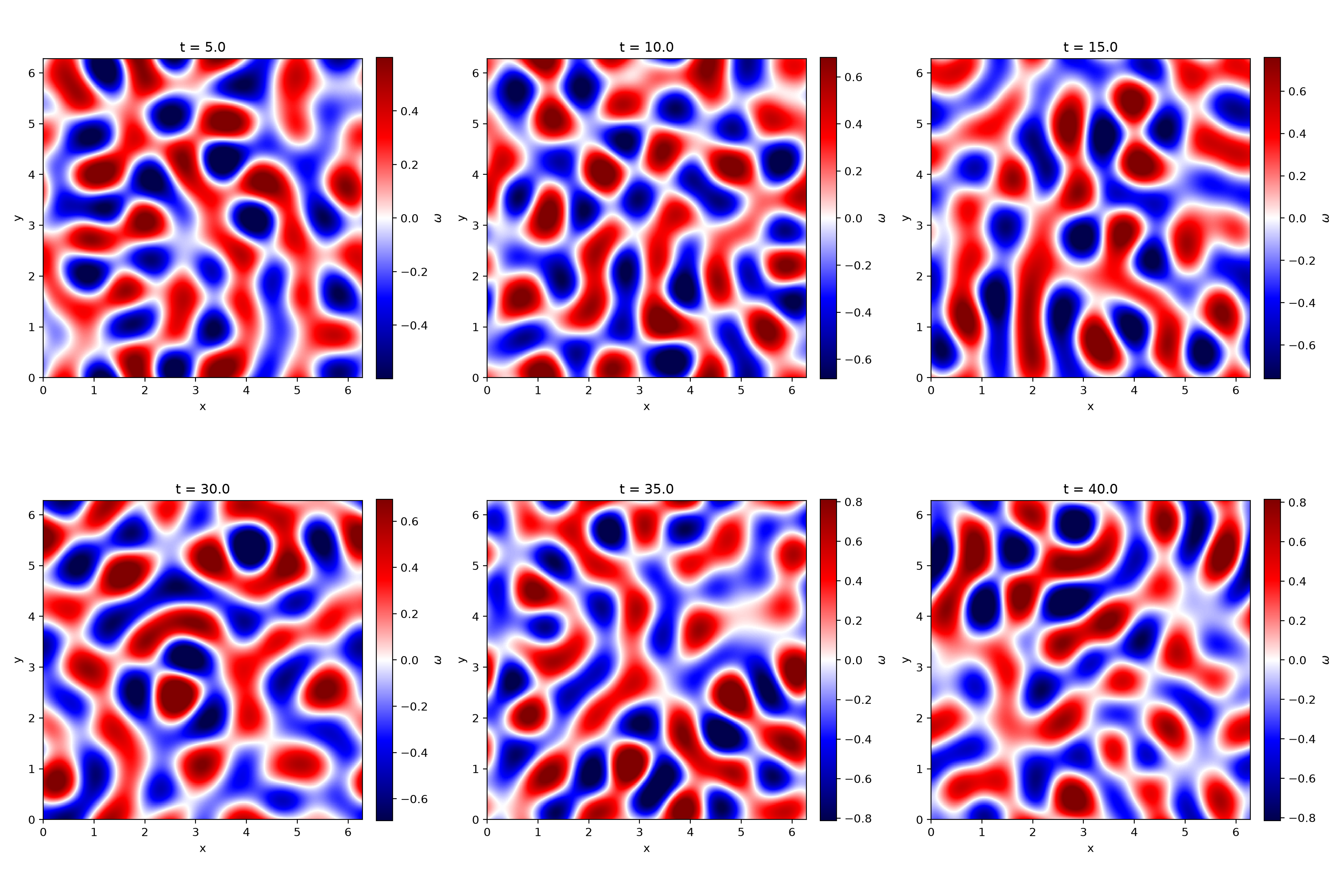}
\caption{GHD vorticity field at $\tau_m = 5.0$ ($\lambda=10.0$, $\eta=5.0$, $\Delta t=0.001$).}
\label{fig:ghd8}
\end{figure*}

\begin{figure*}[t]
\centering
\includegraphics[height=10cm, width=2.0\columnwidth]{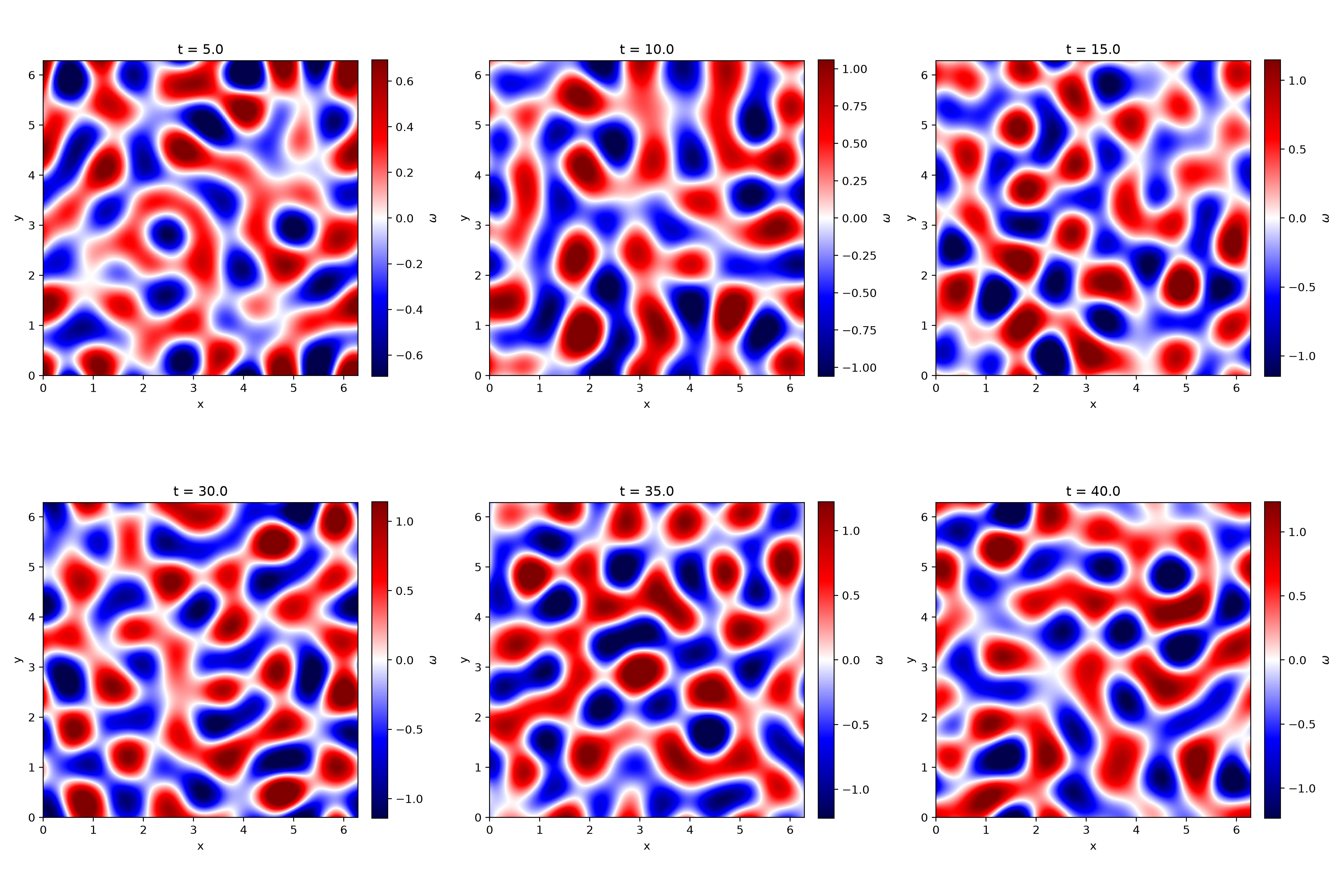}
\caption{GHD vorticity field at $\tau_m = 10.0$ ($\lambda=10.0$, $\eta=5.0$, $\Delta t=0.001$).}
\label{fig:ghd9}
\end{figure*}

\begin{figure*}[t]
\centering
\includegraphics[width=2.0\columnwidth]{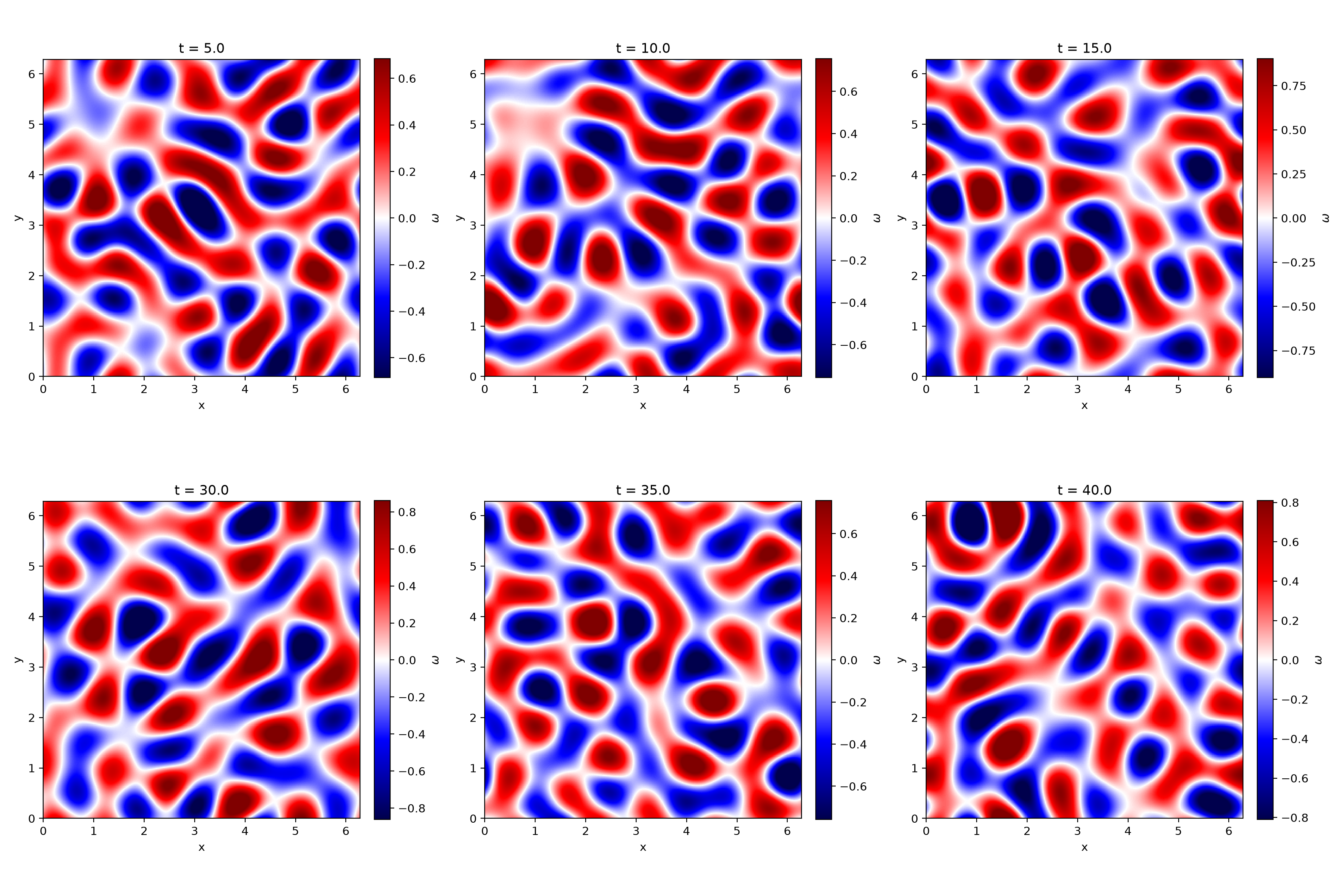}
\caption{GHD vorticity field at $\tau_m = 5.0$ ($\lambda=40.0$, $\eta=5.0$, $\Delta t=0.001$).}
\label{fig:ghd10}
\end{figure*}

\textit{With screening} (Figs.~\ref{fig:ghd8}--\ref{fig:ghd9}--\ref{fig:ghd10}). For
$\lambda=10$ at $\tau_m=5$ and 10, and for $\lambda=40$ at $\tau_m=5$, the same
smooth cells of alternating sign are found, with the same size and the same
range of amplitude as at $\lambda=0$.

The main result of this part is that the memory-driven pattern of $\xi$
survives screening. Even when $\rho_s\sim1/\lambda$ is much smaller than the
box, as for $\lambda=40$, the cells set by the forcing and the elastic stress
keep their shape, and a longer memory still gives a stronger field. Memory
therefore remains effective in the screened fluid, and the vortex cells remain
well formed. The reason is that the forcing and the elastic source act directly
on $\xi$, while screening enters through the relation
$\hat\phi=-\hat\xi/(k^{2}+\lambda^{2})$ between $\xi$ and the velocity. The
effect of screening is thus carried by the velocity, and we look at it in the
energy (Sec.~\ref{sec:energy}).

\subsection{Structure functions}
\label{sec:sf}

The structure functions
$S_{2n}(r)=\langle[\xi(\mathbf x+\mathbf r)-\xi(\mathbf x)]^{2n}\rangle$ were
defined in Sec.~\ref{sec:numerics}. For small $r$ they measure how rough the
field is, and for larger $r$ they show whether the field has a preferred
length scale. Higher moments weigh the
strong, rare events more heavily, so $S_8$ and $S_6$ are the most sensitive to
sharp structures such as vortex edges and wave fronts. All curves are divided
by their maximum, so only their shape is compared.

\subsubsection{Without memory}
\label{sec:sf_nomem}
\begin{figure}[t]
\centering
\begin{subfigure}[b]{\textwidth}
    \centering
\includegraphics[width=0.5\textwidth]{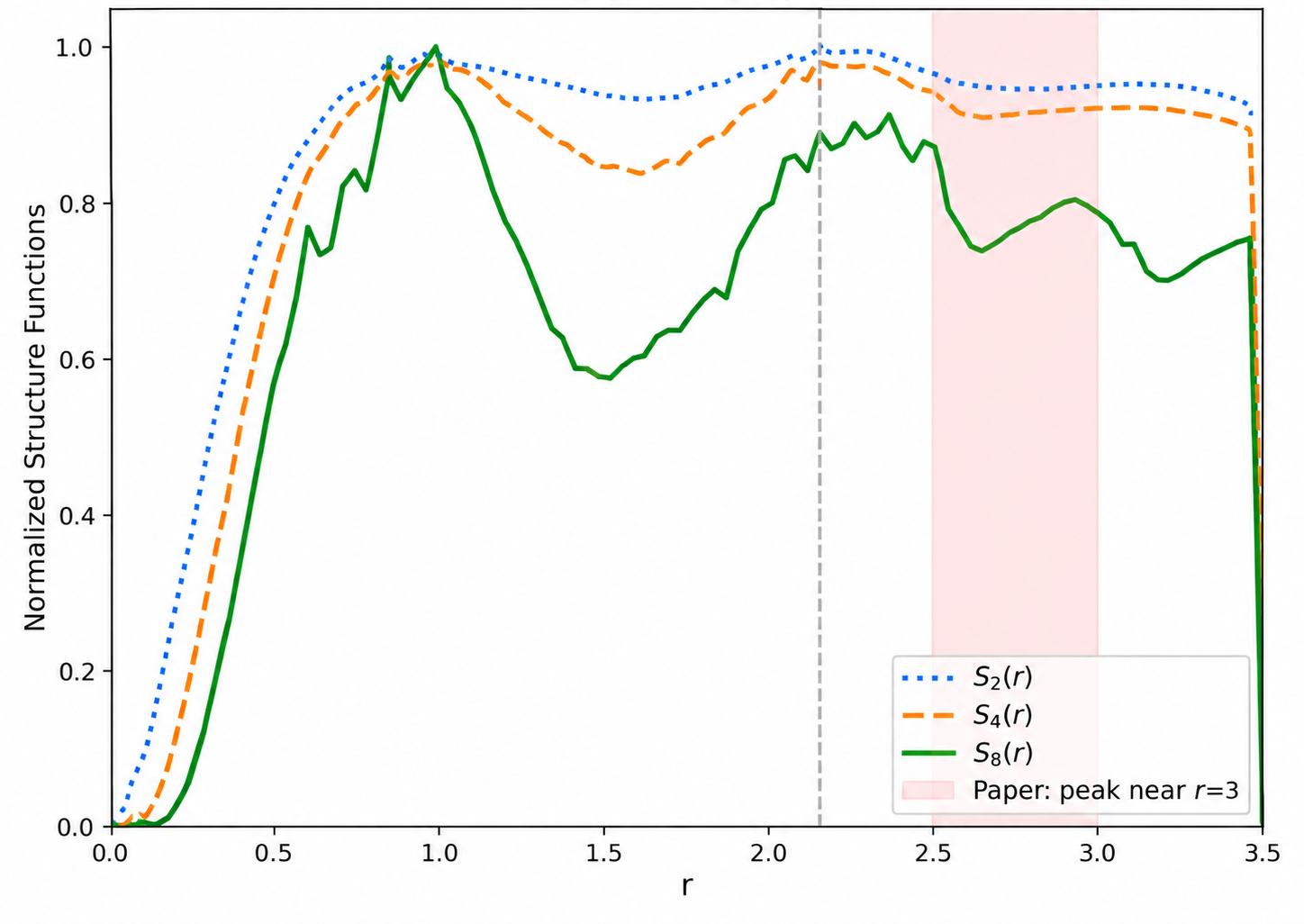}
\caption{}
\end{subfigure}
\begin{subfigure}[b]{\textwidth}
    \centering
\includegraphics[width=0.5\textwidth]{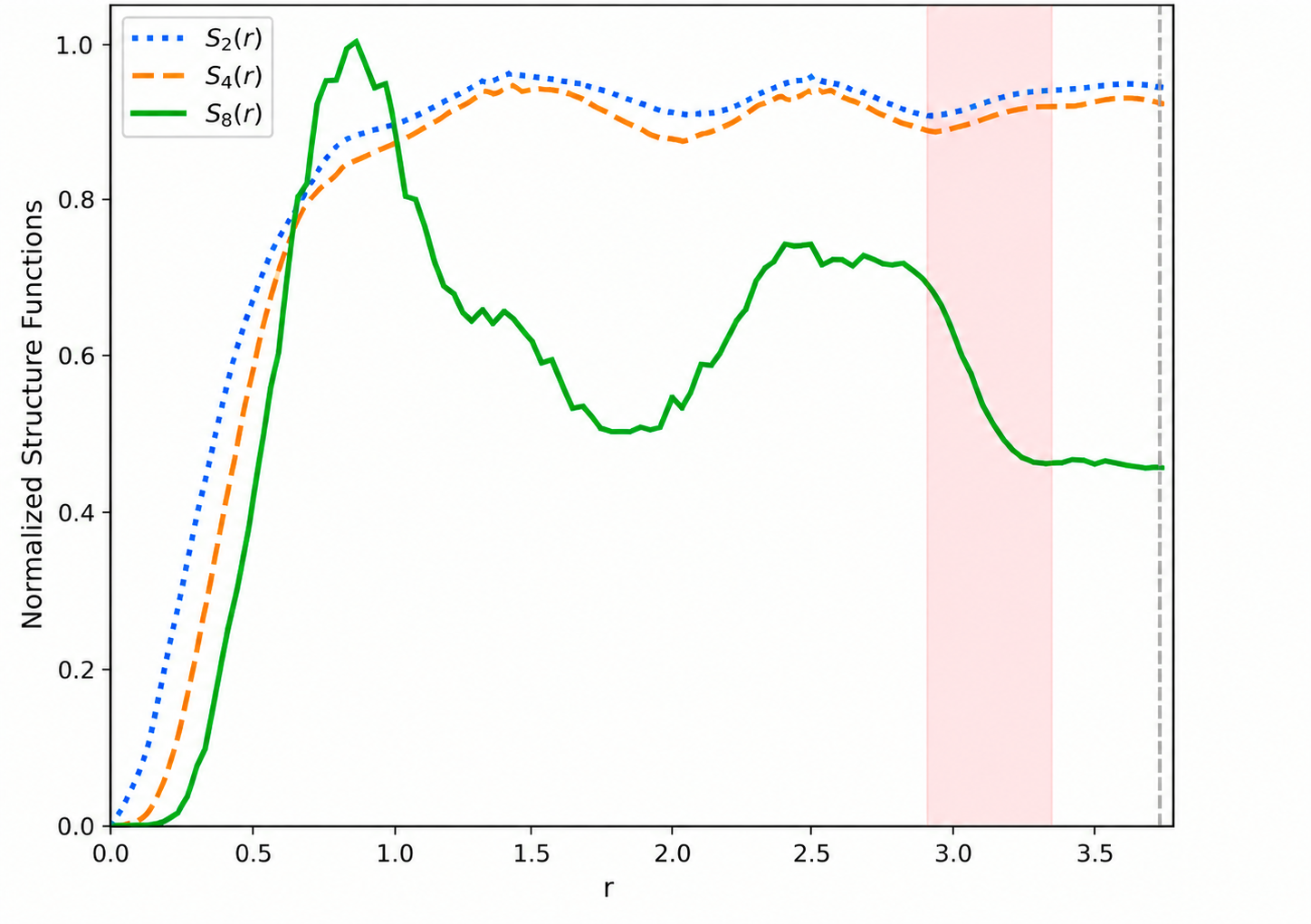}
\caption{}
\end{subfigure}
\begin{subfigure}[b]{\textwidth}
    \centering
\includegraphics[width=0.5\textwidth]{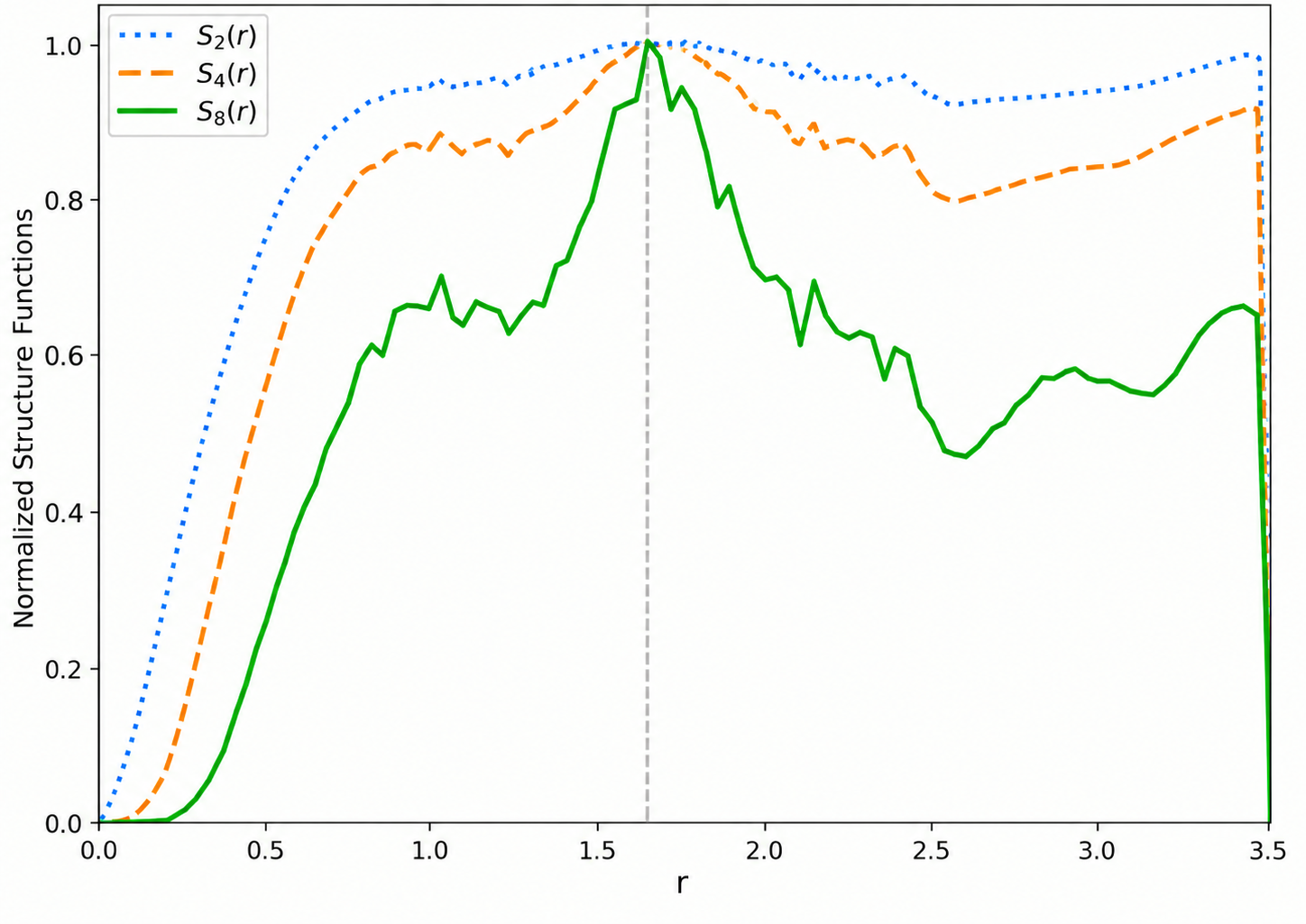}
\caption{}
\end{subfigure}

\vspace{0.3cm}

\caption{ Normalised structure functions for: (a) $\lambda=0.0$, (b) $\lambda=20.0$, (c) $\lambda=40.0$, $\eta=0.005$ with $\tau_m=0.0$ (Navier
-Strokes).}

\label{fig:structurefunc1}

\end{figure}

Figure~\ref{fig:structurefunc1} shows the structure functions for $\tau_m=0$ and
$\eta=0.005$. In the unscreened case, panel (a), $S_2$ and $S_4$ rise quickly
and then stay almost flat near 1, while $S_8$ rises more slowly and varies
irregularly between about 0.6 and 1 with no clear period. This is the
expected result for a field with no preferred length. In the screened cases,
panels (b) and (c), $S_8$ develops broader humps that continue to the largest
separations shown, $r\simeq3.5$, instead of settling to a constant
{compare (a) with (b) and (c); say how many humps you count and at which $r$}.
In a memoryless screened fluid, structure functions that keep oscillating at
large $r$ show long-range order of the vortices, a quasicrystal and not a
liquid, because the structure function of a liquid loses its oscillations after
a few periods [\cite{kukharkin1995}]. Our $\tau_m=0$ runs therefore agree with the
quasicrystal picture of Kukharkin \textit{et al.}, and they give a reference
shape for the memory runs below.

\subsubsection{With memory}
\label{sec:sf_mem}
\begin{figure}[t]
\centering    
\vspace{0.6cm}
\begin{subfigure}[b]{\textwidth}
    \centering
\includegraphics[width=0.50\textwidth]{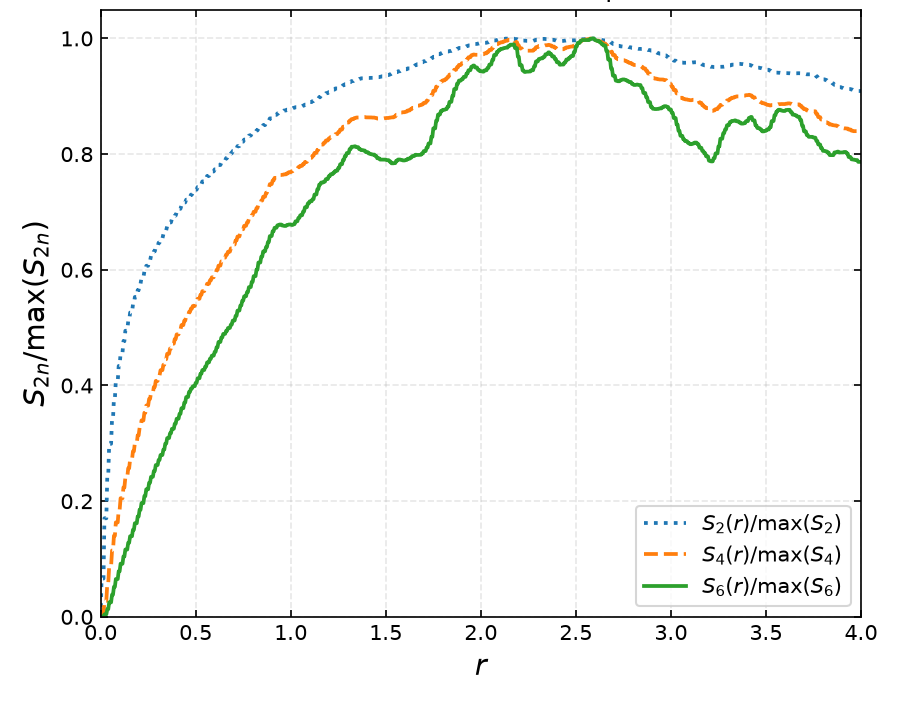}\hfill
\caption{}
\end{subfigure}
\begin{subfigure}[b]{\textwidth}
    \centering
\includegraphics[width=0.50\textwidth]{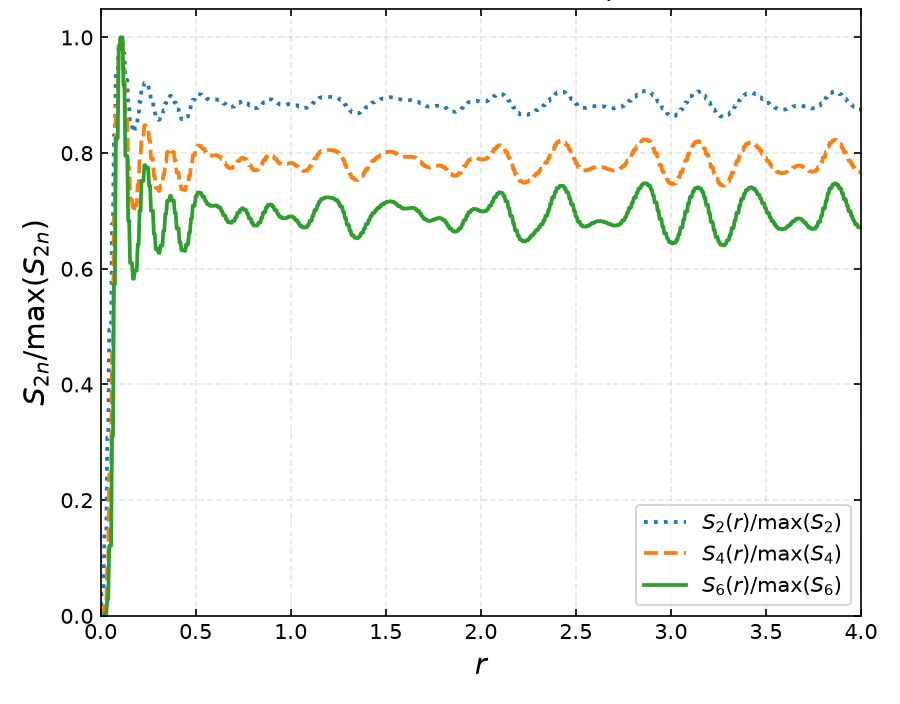}\hfill
\caption{}
\end{subfigure}
\begin{subfigure}[b]{\textwidth}
    \centering
\includegraphics[width=0.50\textwidth]{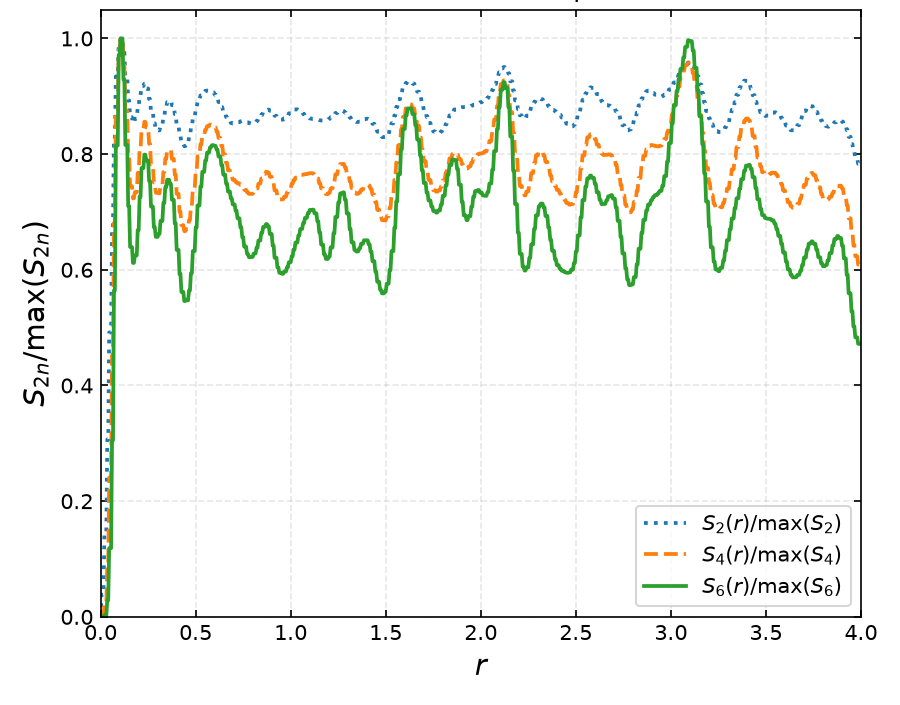}\hfill
\caption{}
\end{subfigure}

\vspace{0.3cm}

\caption{ Normalised structure functions for: $\tau_m=1.0$,(a) $\lambda=0.1$, (b) $\lambda=1.0$, (c) $\lambda=10.0$ at  $\eta=5.0$.}
\label{fig:structurefunc2}

\end{figure}

\begin{figure}[t]
\centering
\begin{subfigure}[b]{\textwidth}
\includegraphics[width=0.50\textwidth]{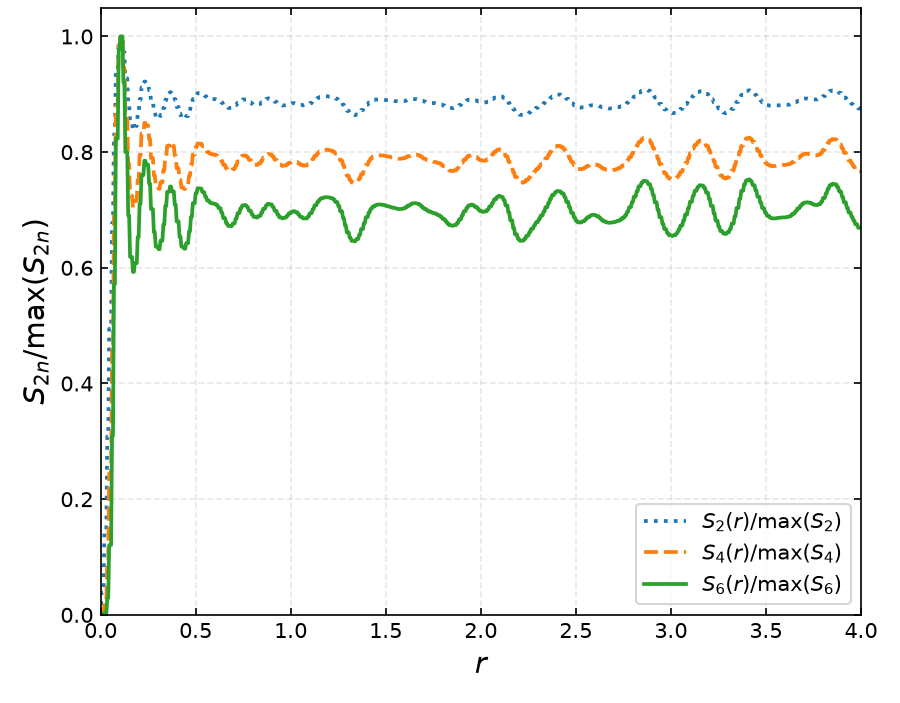}\hfill
\caption{}
\end{subfigure}
\begin{subfigure}[b]{\textwidth}
    \centering
\includegraphics[width=0.50\textwidth]{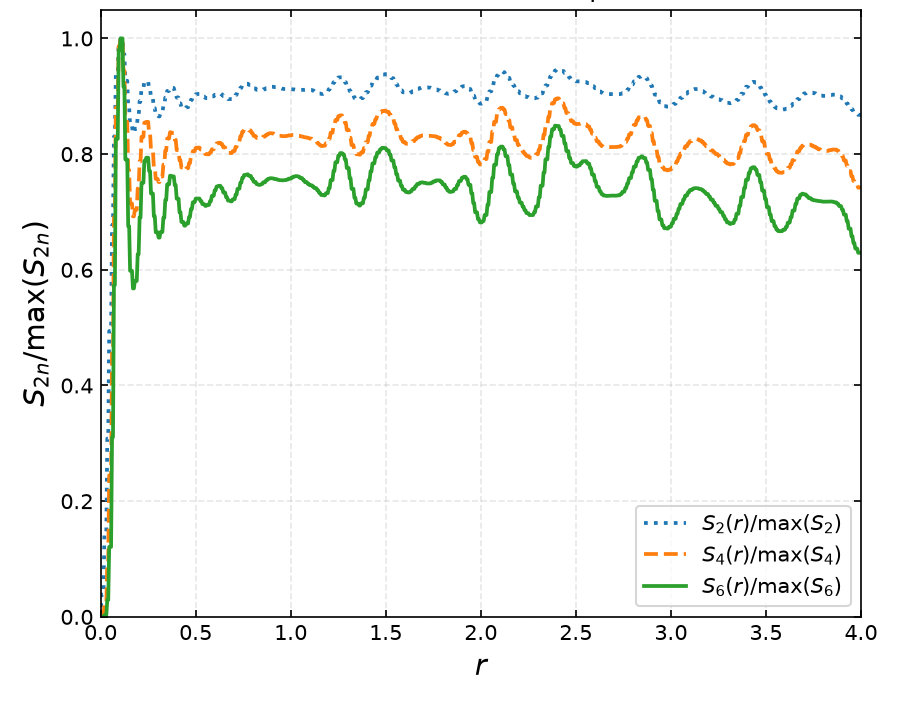}\hfill
\caption{}
\end{subfigure}
\begin{subfigure}[b]{\textwidth}
    \centering
\includegraphics[width=0.50\textwidth]{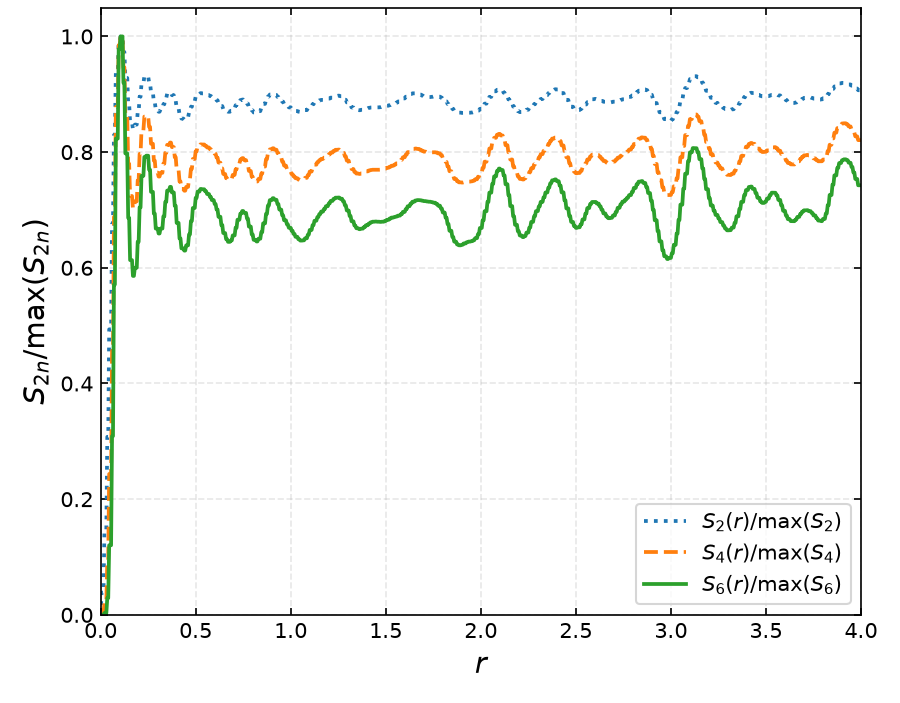}\hfill
\caption{}
\end{subfigure}
\vspace{0.3cm}

\caption{ Normalised structure functions for: $\tau_m=5.0$, (a) $\lambda=0.1$, (b) $\lambda=1.0$, (c) $\lambda=10.0$ at  $\eta=5.0$.}
\label{fig:structurefunc3}
\end{figure}

\begin{figure}[t]
\centering
\begin{subfigure}[b]{\textwidth}
\includegraphics[width=0.450\textwidth]{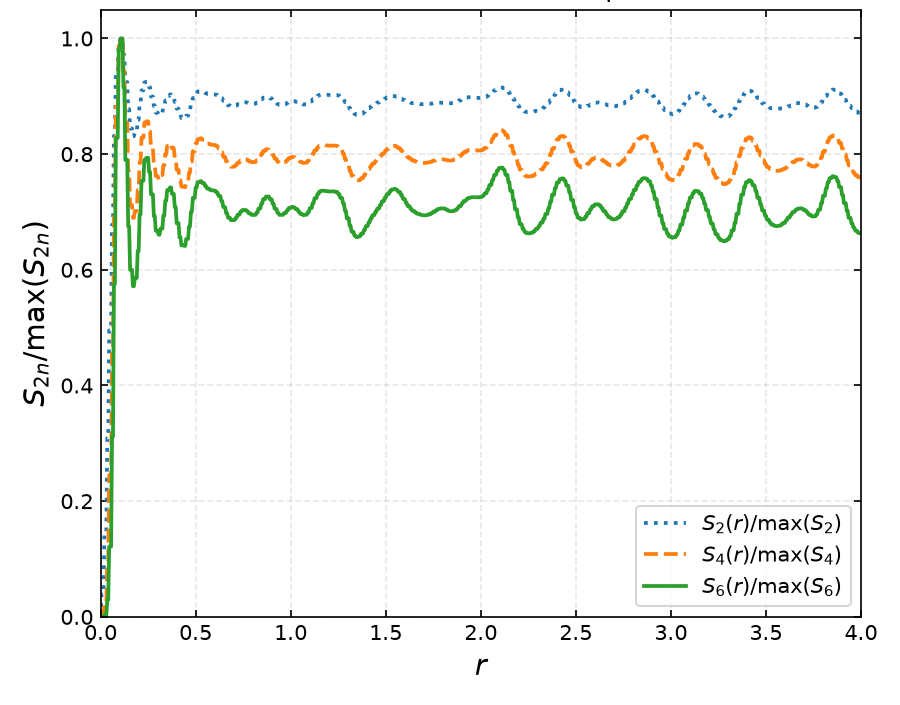}
\caption{}
\end{subfigure}
\begin{subfigure}[b]{\textwidth}
    \centering
\includegraphics[width=0.450\textwidth]{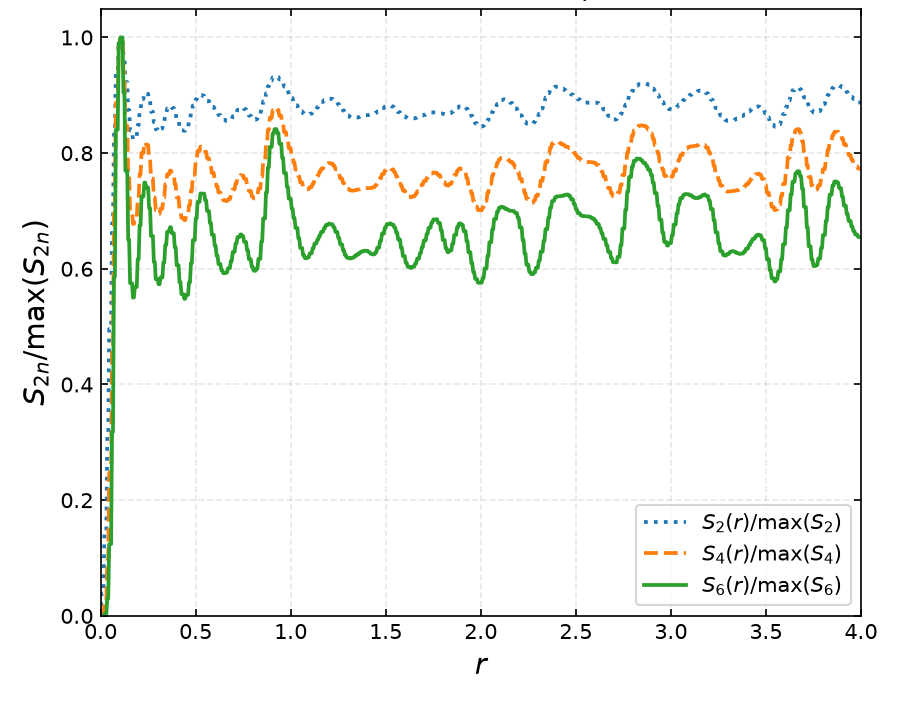}
\caption{}
\end{subfigure}
\begin{subfigure}[b]{\textwidth}
    \centering
\includegraphics[width=0.450\textwidth]{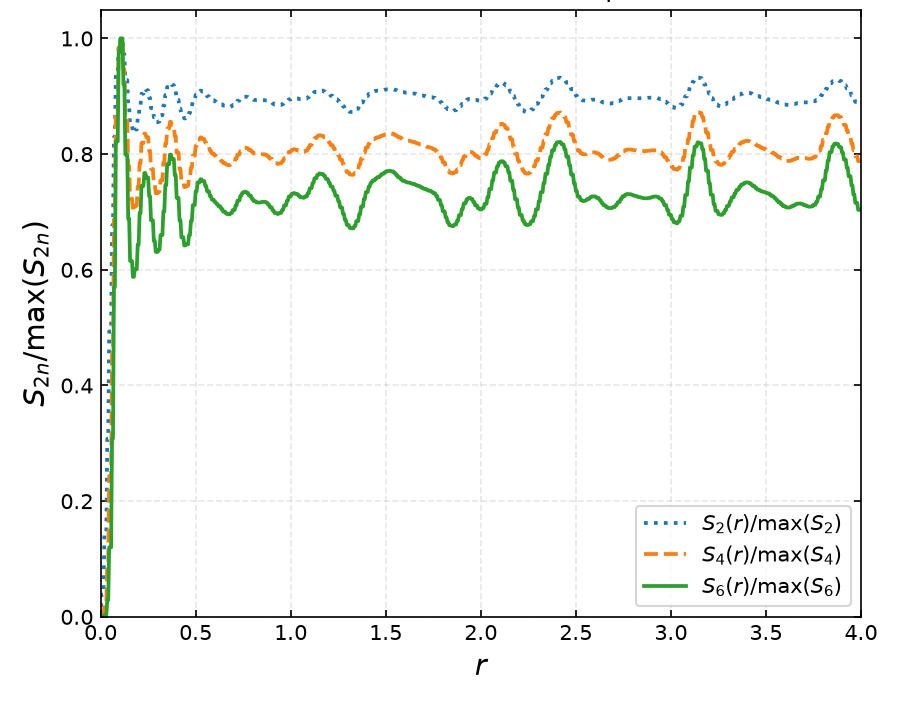}\hfill
\caption{}
\end{subfigure}
\vspace{0.3cm}

\caption{ Normalised structure functions for: $\tau_m=10.0$, (a) $\lambda=0.1$, (b) $\lambda=1.0$, (c) $\lambda=10.0$ at  $\eta=5.0$.}
\label{fig:structurefunc4}
\end{figure}

Figures~\ref{fig:structurefunc2}--\ref{fig:structurefunc3}--\ref{fig:structurefunc4} show the structure functions for
$\tau_m=1$, 5 and 10 at $\lambda=0.1$, 1 and 10, with $\eta=5.0$. The first
value of $\lambda$ is so small that the screening length is much larger than
the box, so panel (a) is effectively an unscreened case.

\textit{$\tau_m=1$} (Fig.~\ref{fig:structurefunc2}). At $\lambda=0.1$ the curves rise
smoothly to a broad maximum at $r\simeq2$--2.5 and show no oscillation,
which is the Navier--Stokes-like shape. At $\lambda=1$ a very sharp peak
appears at $r\simeq0.1$, followed by a plateau on which $S_2$, $S_4$ and $S_6$
oscillate regularly with a small amplitude. At $\lambda=10$ the sharp peak is
followed by a plateau with larger and less regular oscillations; in $S_6$ the
largest of these are near $r\simeq1.6$, 2.1 and 3.1.

\textit{$\tau_m=5$} (Fig.~\ref{fig:structurefunc3}). All three panels now show the sharp
peak at small $r$ and the regular oscillations on the plateau, including
$\lambda=0.1$. The three panels are very similar to each other
{check the oscillation period in each panel}.

\textit{$\tau_m=10$} (Fig.~\ref{fig:structurefunc4}). The same holds as for $\tau_m=5$.

Two things stand out. First, the oscillations switch on as $\tau_m$ is raised:
at $\tau_m=1$ they are absent for $\lambda=0.1$ and present for $\lambda\ge1$,
while at $\tau_m\ge5$ they are present for all $\lambda$. Second, once $\tau_m$
is large they depend only weakly on $\lambda$ over the range 0.1--10. Memory
alone is therefore enough to give oscillating structure functions, even when
screening is negligible.

\newpage
\newpage


\subsection{Energy and energy spectra}
\label{sec:energy}

\subsubsection{Energy}
\label{sec:res_energy}
\begin{figure}[t]
\centering
\includegraphics[width=1.0\columnwidth]{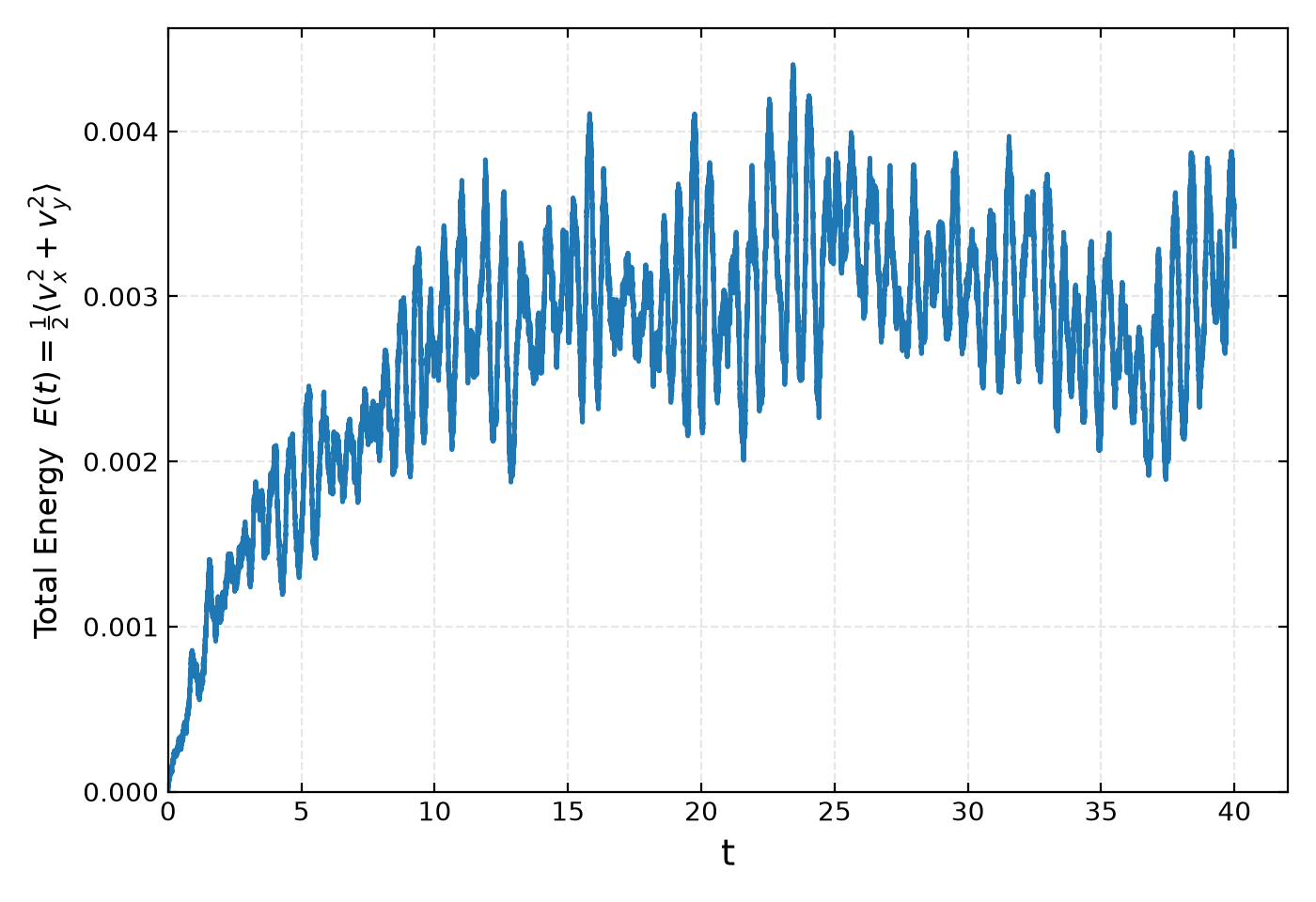}
\caption{Total Energy vs Time at $\tau_m = 5.0$ ($\lambda=0.0$, $\eta=5.0$, $\Delta t=0.001$).}
\label{fig:ghd11}
\end{figure}

\begin{figure}[t]
\centering
\includegraphics[width=1.0\columnwidth]{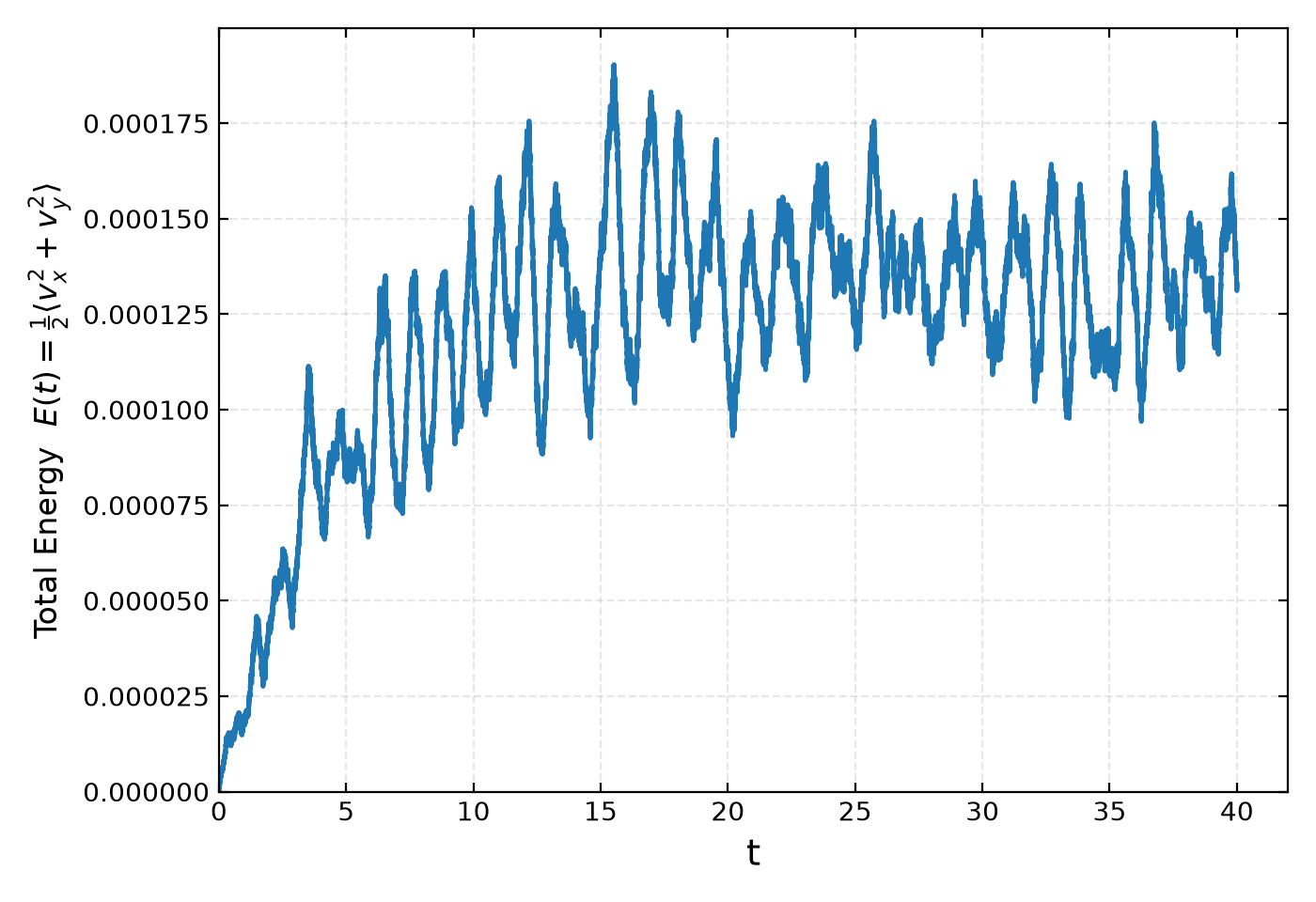}
\caption{Total Energy vs Time at $\tau_m = 5.0$ ($\lambda=10.0$, $\eta=5.0$, $\Delta t=0.001$).}
\label{fig:ghd12}
\end{figure}

\begin{figure}[t]
\centering
\includegraphics[width=1.0\columnwidth]{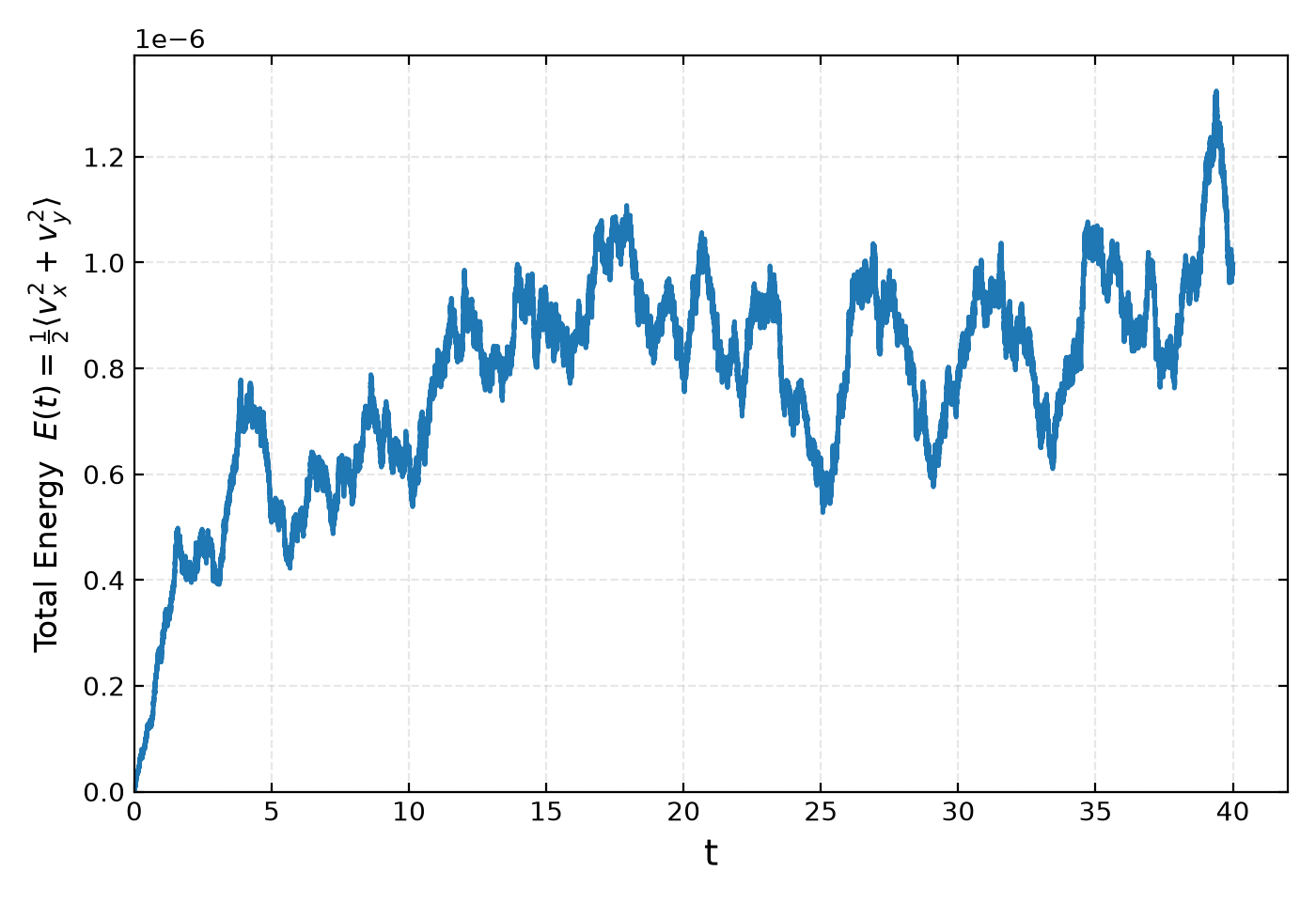}
\caption{Total Energy vs Time at $\tau_m = 5.0$ ($\lambda=40.0$, $\eta=5.0$, $\Delta t=0.001$).}
\label{fig:ghd13}
\end{figure}

Figures~\ref{fig:ghd11}--\ref{fig:ghd12}--\ref{fig:ghd13}(a)--(c) show the total energy
$E(t)=\tfrac12\langle v_x^{2}+v_y^{2}\rangle$ at $\tau_m=5$ for $\lambda=0$, 10
and 40. In all three cases the energy starts at zero, grows while the forcing
puts energy into the flow, and reaches a statistically steady but strongly
fluctuating state after $t\simeq10$--15. The fluctuations are visible in every
panel and are a sign that the memory keeps exchanging energy between the flow
and the stored elastic stress.

The level of the steady state depends strongly on $\lambda$. It is about
$3\times10^{-3}$ for $\lambda=0$, about $1.3\times10^{-4}$ for $\lambda=10$ and
about $9\times10^{-7}$ for $\lambda=40$ {read from the plots}. Each
step in $\lambda$ lowers the energy by orders of magnitude. The ratios to the
unscreened value are about $0.04$ for $\lambda=10$ and $3\times10^{-4}$ for
$\lambda=40$.

These ratios follow from a simple estimate. Since $\hat v=ik\hat\phi$ and
$\hat\phi=-\hat\xi/(k^{2}+\lambda^{2})$, a given $\xi$ at the forcing scale
$k_f\simeq5$ gives a velocity smaller by the factor
$k_f^{2}/(k_f^{2}+\lambda^{2})$. The energy is the square of the velocity, so
it should fall by $[k_f^{2}/(k_f^{2}+\lambda^{2})]^{2}$, which is about $0.04$ for
$\lambda=10$ and $2.4\times10^{-4}$ for $\lambda=40$. This agrees with the
measured values. The fall of the energy is thus the direct effect of screening
on the velocity, and it occurs although the pattern of $\xi$ is almost
unchanged (Sec.~\ref{sec:res_both}).

\subsubsection{Energy spectra}
\label{sec:res_spectra}
\begin{figure}[t]
\centering
\includegraphics[width=1.0\columnwidth]{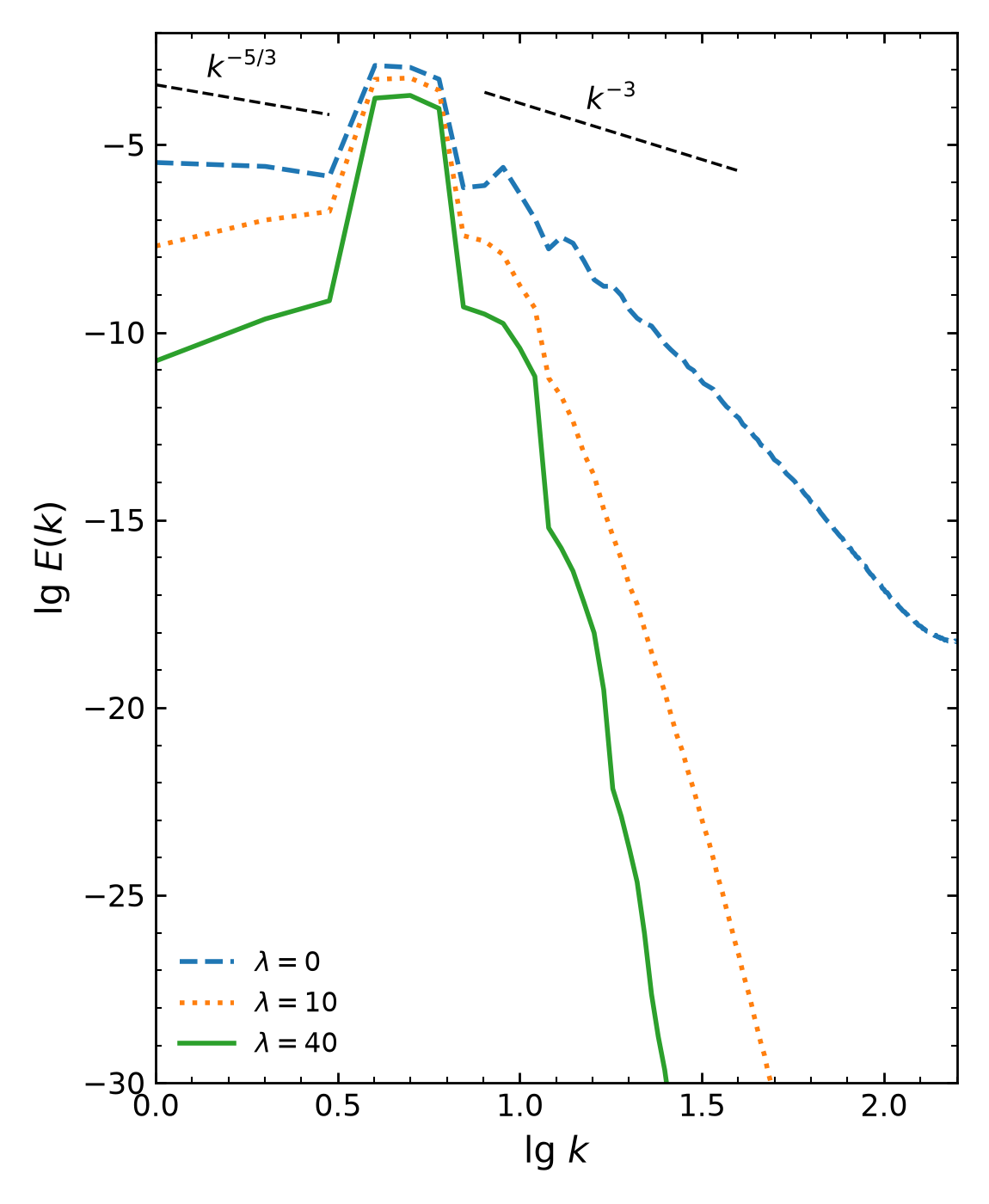}
\caption{Energy spectra for $4 < k_f < 6$ at $t \in [0,40]$ for  $\tau_m = 5.0$,$\lambda=0, 10, 40.0$, $\eta=5.0$, $\Delta t=0.001$.}
\label{fig:ghd14}
\end{figure}

Figure~\ref{fig:ghd14} shows the energy spectra $E(k)$ at $\tau_m=5$, averaged
over $t\in[0,40]$, for $\lambda=0$, 10 and 40. For $\lambda=0$ the spectrum
extends to large $k$. For $\lambda=10$ and 40 it falls much faster beyond the
forcing band, and the fall is steeper for the larger $\lambda$. This is the
steepening of the spectrum with $\lambda$ expected for a screened flow .
At $\eta=5.0$ the large viscosity damps the scales beyond the forcing band, so
the flow has no inertial range. The curves therefore show the trend with
$\lambda$ and cannot be fitted by power laws, and the dashed lines in the figure
are only guides {add a $k^{-11/3}$ guide, the expected slope for $k\ll\lambda$}.
The steeper spectrum together with the lower energy shows that screening
removes energy from the small scales as well as from the flow as a whole.

\section{Interpretation and discussion}
\label{sec:disc}

The results show that screening and memory act through different routes.
Screening enters through the relation between $\xi$ and the velocity, so it
changes the energy and the spectrum but not the pattern of $\xi$. Memory enters
through the elastic source, so it changes the pattern of $\xi$ but not the
way the velocity is obtained from it. This is why the two effects can be
combined without one removing the other, and it is the reason the memory-driven
waves survive in a screened fluid.

The oscillating structure functions are the point that needs most care. In a
memoryless screened fluid they signal a vortex quasicrystal [\cite{kukharkin1995}]. With memory
they also appear at $\lambda=0.1$, where no screened vortex lattice can exist,
so the transverse shear waves, whose speed $\sqrt{\eta/\tau_m}$ sets a length
scale, are the likely cause. Oscillations alone can therefore no longer be used
as proof of vortex order. Telling the two causes apart needs a direct test, such
as following the vortex trajectories or comparing the period of the oscillations
with $\rho_s$ and with the shear-wave wavelength.

The most important open case is strong screening. Kukharkin \textit{et al.}\
noted that coherent vortices also exist for $k_f\ll\lambda$ and left this range
for later work [\cite{kukharkin1995}]; our $\lambda=40$ runs lie in it. One might expect strong
screening to slow the large scales and bring the fluid closer to the Newtonian
limit, but we cannot yet say whether it does, because the structure functions
for $\lambda=40$ with memory have not been computed.

The waves found here extend the transverse shear waves of isolated GHD vortex
patches [\cite{dharodi2014}] to forced, statistically steady flow with many vortices, with
the linear analysis of Sec.~\ref{sec:linear} as their mechanism. This is relevant
to strongly coupled dusty plasmas, where memory and screening both occur, and to
biological fluids such as mucus and synovial fluid, whose Maxwell times are
comparable to those used here.

\section{Connections to Strongly Coupled Dusty Plasma}

The phenomenology reported here for the forced, statistically turbulent GHD system is consistent with, and extends, the isolated vorticity-patch results of Dharodi \emph{et al.} \cite{dharodi2014}, who first demonstrated within this same GHD formalism that an initially smooth, circular vorticity patch in a strongly coupled dusty plasma medium radiates transverse shear waves outward at a speed $v_p=\sqrt{\eta/\tau_m}$ with amplitude falling off as $1/\sqrt{r}$, while the corresponding Newtonian ($\tau_m=0$) patch remains essentially stationary and stable. They further showed, using sharp-edged vorticity profiles, that the interplay between Kelvin--Helmholtz destabilization and the emitted transverse shear wave fronts leads to substantially more efficient mixing in the visco-elastic medium than in the Newtonian case, and confirmed the wave phase speed and intensity scaling both from the GHD continuum model and from companion molecular-dynamics (Yukawa-potential) simulations of the underlying dusty-plasma system.Our simulations show the same wave activity in a continuously forced, multi-vortex setting, and the waves persist when a screening length is added. The linear stability analysis of Sec. ~\ref{sec:linear} supplies the analytic mechanism, an elastic instability that is independent of Reynolds number, underlying the wave emission they observed numerically.

Beyond strongly coupled dusty plasma, the present results are directly relevant to biological fluids that exhibit comparable Maxwell relaxation times --- mucus, synovial fluid and cytoplasm --- where memory-driven transverse waves and enhanced mixing may play a functional role in transport processes, and to any two-dimensional or quasi-two-dimensional geophysical or astrophysical flow in which an effective elastic memory arises from sub-grid or kinetic-scale correlations.

\section{Summary and Conclusions}
We have presented a systematic numerical and analytical investigation of two-dimensional viscoelastic turbulence within the Generalized Hydrodynamic (GHD) framework, with particular emphasis on the role of finite stress memory in strongly coupled dusty-plasma dynamics. The study follows a staged computational approach, beginning with the Burgers equation as a benchmark for the numerical implementation, followed by the Newtonian Navier–Stokes and Kukharkin potential-vorticity models, and culminating in the full GHD system. This strategy provides a controlled framework for identifying dynamical features that arise specifically from the finite memory of the medium.

The principal control parameter in the present study is the Maxwell relaxation time, ($\tau_m$), which characterizes the timescale over which the stress-memory field relaxes. By systematically varying ($\tau_m$), we demonstrate a continuous evolution from predominantly Newtonian-like dynamics to strongly viscoelastic behavior. In the limit of small ($\tau_m$), the GHD dynamics approach the Navier–Stokes description, and the vorticity field is characterized primarily by smooth and coherent structures. With increasing ($\tau_m$), spiral structures develop around the vortices and are accompanied by the emission of transverse shear waves. At sufficiently large relaxation times, the flow becomes increasingly dominated by interacting wave fronts, while coherent vortices remain embedded within the wave field. Thus, finite stress memory does not simply perturb the Newtonian flow; it introduces a qualitatively different dynamical response involving the conversion of coherent rotational structures into coupled vortex–wave states.

The statistical analysis provides further evidence for the systematic influence of memory on turbulent dynamics. The second-order velocity structure function, ($S_2(r)$), becomes progressively flatter with increasing ($\tau_m$), indicating a reduction in the relative contribution of viscous dissipation at small scales. At the same time, the higher-order structure functions ($S_4(r)$) and ($S_6(r)$) increase relative to ($S_2(r)$), indicating enhanced intermittency and a greater contribution from intense velocity-difference events. These statistical signatures are consistent with the direct numerical observation of localized spiral structures and transverse shear-wave emission. The results therefore suggest that stress memory modifies not only the morphology of individual coherent structures but also the statistical organization of turbulent fluctuations.

Taken together, the numerical and analytical results establish ($\tau_m$) as a physically meaningful control parameter governing the transition between Newtonian-like and viscoelastic turbulent states. Increasing the memory time leads systematically to stronger elastic effects, enhanced wave activity, reduced apparent small-scale viscous dissipation, and increased intermittency. Within the range of parameters investigated here, this evolution is monotonic, with no distinct threshold or saturation of the memory effects being identified.

The results are relevant to the dynamics of strongly coupled dusty plasmas, where collective correlations give rise to viscoelastic behavior and transverse shear waves. More broadly, the underlying mechanism may be applicable to other complex fluids in which finite stress-memory timescales influence coherent structures and transport. The present study therefore provides a link between the microscopic origin of correlated interactions and macroscopic turbulent phenomena mediated by elastic memory.

The present results should nevertheless be interpreted within the scope of the model and parameter space considered. The analysis is restricted to two-dimensional, incompressible GHD dynamics and does not include temperature evolution, compressibility, three-dimensional vortex stretching, or a detailed kinetic description of the dusty-plasma system. Consequently, the conclusions concerning turbulence statistics and the memory-controlled transition should not be directly extrapolated to regimes in which these additional physical processes become important.

Overall, the study demonstrates that stress memory can fundamentally reorganize turbulent dynamics in strongly coupled media. The combination of coherent-structure analysis, statistical characterization through velocity structure functions, and linear stability theory provides a unified description of the transition from Newtonian-like vortical dynamics to a viscoelastic state characterized by transverse shear-wave emission and enhanced intermittency.




A quantitative comparisons with dusty-plasma experiments and particle-based simulations would provide an important validation of the GHD predictions. Incorporating additional physical effects such as temperature, compressibility, and magnetic fields, as well as investigating related phenomena in other viscoelastic complex fluids, would further clarify the generality and applicability of the memory-driven mechanisms identified in this study.

\section*{\textbf{}data and code availability}
Data from this study and the computer scripts can be obtained from the authors upon reasonable request.
  
\section*{Conflicts of Interest}
No conflicts of interest, financial or otherwise, are declared by the authors.

\section*{Author Contributions} 
 SD, RM, and AG planned the research;  SD and RM carried out the calculations and analysed the numerical data; RM and AG prepared the tables, figures, and the draft of the manuscript; SD, RM and AG then revised the manuscript in detail and approved the final version.

\begin{acknowledgments}
One of the authors, RM, thank IUCAA, Pune, for support through visiting associateship program. Part of the simulations are carried out in the Sikkim University `Brahmagupta' high performance computational facility as well as IUCAA HPC cluster `Pegasus'.
\end{acknowledgments}


\newpage
\bibliographystyle{apsrev4-2}
\bibliography{reference}

\begin{thebibliography}{25}%
\makeatletter
\providecommand \@ifxundefined [1]{%
 \@ifx{#1\undefined}
}%
\providecommand \@ifnum [1]{%
 \ifnum #1\expandafter \@firstoftwo
 \else \expandafter \@secondoftwo
 \fi
}%
\providecommand \@ifx [1]{%
 \ifx #1\expandafter \@firstoftwo
 \else \expandafter \@secondoftwo
 \fi
}%
\providecommand \natexlab [1]{#1}%
\providecommand \enquote  [1]{``#1''}%
\providecommand \bibnamefont  [1]{#1}%
\providecommand \bibfnamefont [1]{#1}%
\providecommand \citenamefont [1]{#1}%
\providecommand \href@noop [0]{\@secondoftwo}%
\providecommand \href [0]{\begingroup \@sanitize@url \@href}%
\providecommand \@href[1]{\@@startlink{#1}\@@href}%
\providecommand \@@href[1]{\endgroup#1\@@endlink}%
\providecommand \@sanitize@url [0]{\catcode `\\12\catcode `\$12\catcode `\&12\catcode `\#12\catcode `\^12\catcode `\_12\catcode `\%12\relax}%
\providecommand \@@startlink[1]{}%
\providecommand \@@endlink[0]{}%
\providecommand \url  [0]{\begingroup\@sanitize@url \@url }%
\providecommand \@url [1]{\endgroup\@href {#1}{\urlprefix }}%
\providecommand \urlprefix  [0]{URL }%
\providecommand \Eprint [0]{\href }%
\providecommand \doibase [0]{https://doi.org/}%
\providecommand \selectlanguage [0]{\@gobble}%
\providecommand \bibinfo  [0]{\@secondoftwo}%
\providecommand \bibfield  [0]{\@secondoftwo}%
\providecommand \translation [1]{[#1]}%
\providecommand \BibitemOpen [0]{}%
\providecommand \bibitemStop [0]{}%
\providecommand \bibitemNoStop [0]{.\EOS\space}%
\providecommand \EOS [0]{\spacefactor3000\relax}%
\providecommand \BibitemShut  [1]{\csname bibitem#1\endcsname}%
\let\auto@bib@innerbib\@empty
\bibitem [{\citenamefont {Landau}\ and\ \citenamefont {Lifshitz}(1984)}]{landau}%
  \BibitemOpen
  \bibfield  {author} {\bibinfo {author} {\bibfnamefont {L.~D.}\ \bibnamefont {Landau}}\ and\ \bibinfo {author} {\bibfnamefont {E.~M.}\ \bibnamefont {Lifshitz}},\ }\href@noop {} {\  (\bibinfo {year} {1984})}\BibitemShut {NoStop}%
\bibitem [{\citenamefont {Frisch}\ and\ \citenamefont {Donnelly}(1996)}]{frisch1996}%
  \BibitemOpen
  \bibfield  {author} {\bibinfo {author} {\bibfnamefont {U.}~\bibnamefont {Frisch}}\ and\ \bibinfo {author} {\bibfnamefont {R.~J.}\ \bibnamefont {Donnelly}},\ }\href@noop {} {\bibinfo {title} {Turbulence: the legacy of an kolmogorov}} (\bibinfo {year} {1996})\BibitemShut {NoStop}%
\bibitem [{\citenamefont {Chakraborty}\ and\ \citenamefont {Bhattacharjee}(2007)}]{chakraborty2007}%
  \BibitemOpen
  \bibfield  {author} {\bibinfo {author} {\bibfnamefont {S.}~\bibnamefont {Chakraborty}}\ and\ \bibinfo {author} {\bibfnamefont {J.}~\bibnamefont {Bhattacharjee}},\ }\href@noop {} {\bibfield  {journal} {\bibinfo  {journal} {Physical Review E—Statistical, Nonlinear, and Soft Matter Physics}\ }\textbf {\bibinfo {volume} {76}},\ \bibinfo {pages} {036304} (\bibinfo {year} {2007})}\BibitemShut {NoStop}%
\bibitem [{\citenamefont {Krommes}(2002)}]{krommes2002}%
  \BibitemOpen
  \bibfield  {author} {\bibinfo {author} {\bibfnamefont {J.~A.}\ \bibnamefont {Krommes}},\ }\href@noop {} {\bibfield  {journal} {\bibinfo  {journal} {Physics Reports}\ }\textbf {\bibinfo {volume} {360}},\ \bibinfo {pages} {1} (\bibinfo {year} {2002})}\BibitemShut {NoStop}%
\bibitem [{\citenamefont {Drazin}(2002)}]{drazin}%
  \BibitemOpen
  \bibfield  {author} {\bibinfo {author} {\bibfnamefont {P.~G.}\ \bibnamefont {Drazin}},\ }\href@noop {} {\bibfield  {journal} {\bibinfo  {journal} {Intoduction to Hydrodynamic Stability (Cambridge text in applied mathematics University Press, Cambridge, England)}\ } (\bibinfo {year} {2002})}\BibitemShut {NoStop}%
\bibitem [{\citenamefont {Hasegawa}\ and\ \citenamefont {Mima}(1977)}]{hasegawa1977}%
  \BibitemOpen
  \bibfield  {author} {\bibinfo {author} {\bibfnamefont {A.}~\bibnamefont {Hasegawa}}\ and\ \bibinfo {author} {\bibfnamefont {K.}~\bibnamefont {Mima}},\ }\href@noop {} {\bibfield  {journal} {\bibinfo  {journal} {Physical Review Letters}\ }\textbf {\bibinfo {volume} {39}},\ \bibinfo {pages} {205} (\bibinfo {year} {1977})}\BibitemShut {NoStop}%
\bibitem [{\citenamefont {Kukharkin}\ \emph {et~al.}(1995)\citenamefont {Kukharkin}, \citenamefont {Orszag},\ and\ \citenamefont {Yakhot}}]{kukharkin1995}%
  \BibitemOpen
  \bibfield  {author} {\bibinfo {author} {\bibfnamefont {N.~N.}\ \bibnamefont {Kukharkin}}, \bibinfo {author} {\bibfnamefont {S.~A.}\ \bibnamefont {Orszag}},\ and\ \bibinfo {author} {\bibfnamefont {V.}~\bibnamefont {Yakhot}},\ }\href@noop {} {\bibfield  {journal} {\bibinfo  {journal} {Physical Review Letters}\ }\textbf {\bibinfo {volume} {75}},\ \bibinfo {pages} {2486} (\bibinfo {year} {1995})}\BibitemShut {NoStop}%
\bibitem [{\citenamefont {J.}\ and\ \citenamefont {Ganesh}(2010)}]{ashwin}%
  \BibitemOpen
  \bibfield  {author} {\bibinfo {author} {\bibfnamefont {A.}~\bibnamefont {J.}}\ and\ \bibinfo {author} {\bibfnamefont {R.}~\bibnamefont {Ganesh}},\ }\href@noop {} {\bibfield  {journal} {\bibinfo  {journal} {Phys. Rev. Lett.}\ }\textbf {\bibinfo {volume} {104}},\ \bibinfo {pages} {215003} (\bibinfo {year} {2010})}\BibitemShut {NoStop}%
\bibitem [{\citenamefont {Gupta}(2022)}]{Gupta2022}%
  \BibitemOpen
  \bibfield  {author} {\bibinfo {author} {\bibfnamefont {A.}~\bibnamefont {Gupta}},\ }\href {https://doi.org/10.1007/s41614-022-00082-4} {\bibfield  {journal} {\bibinfo  {journal} {Rev. Mod. Plasma Phys.}\ }\textbf {\bibinfo {volume} {6}},\ \bibinfo {pages} {21} (\bibinfo {year} {2022})}\BibitemShut {NoStop}%
\bibitem [{\citenamefont {Tiwari}\ \emph {et~al.}(2012)\citenamefont {Tiwari}, \citenamefont {Das}, \citenamefont {Angom}, \citenamefont {Patel},\ and\ \citenamefont {Kaw}}]{sanat}%
  \BibitemOpen
  \bibfield  {author} {\bibinfo {author} {\bibfnamefont {S.~K.}\ \bibnamefont {Tiwari}}, \bibinfo {author} {\bibfnamefont {A.}~\bibnamefont {Das}}, \bibinfo {author} {\bibfnamefont {D.}~\bibnamefont {Angom}}, \bibinfo {author} {\bibfnamefont {B.~G.}\ \bibnamefont {Patel}},\ and\ \bibinfo {author} {\bibfnamefont {P.}~\bibnamefont {Kaw}},\ }\href@noop {} {\bibfield  {journal} {\bibinfo  {journal} {Physics of Plasmas (1994-present)}\ }\textbf {\bibinfo {volume} {19}} (\bibinfo {year} {2012})}\BibitemShut {NoStop}%
\bibitem [{\citenamefont {Gupta}\ \emph {et~al.}(2014)\citenamefont {Gupta}, \citenamefont {Ganesh},\ and\ \citenamefont {Joy}}]{Gupta_POP2014}%
  \BibitemOpen
  \bibfield  {author} {\bibinfo {author} {\bibfnamefont {A.}~\bibnamefont {Gupta}}, \bibinfo {author} {\bibfnamefont {R.}~\bibnamefont {Ganesh}},\ and\ \bibinfo {author} {\bibfnamefont {A.}~\bibnamefont {Joy}},\ }\href@noop {} {\bibfield  {journal} {\bibinfo  {journal} {Physics of Plasmas}\ }\textbf {\bibinfo {volume} {21}},\ \bibinfo {pages} {073707} (\bibinfo {year} {2014})}\BibitemShut {NoStop}%
\bibitem [{\citenamefont {Diaw}\ and\ \citenamefont {Murillo}(2015)}]{Diaw2015}%
  \BibitemOpen
  \bibfield  {author} {\bibinfo {author} {\bibfnamefont {A.}~\bibnamefont {Diaw}}\ and\ \bibinfo {author} {\bibfnamefont {M.~S.}\ \bibnamefont {Murillo}},\ }\href {https://doi.org/10.1103/PhysRevE.92.013107} {\bibfield  {journal} {\bibinfo  {journal} {Phys. Rev. E}\ }\textbf {\bibinfo {volume} {92}},\ \bibinfo {pages} {013107} (\bibinfo {year} {2015})}\BibitemShut {NoStop}%
\bibitem [{\citenamefont {Nosenkol}\ and\ \citenamefont {Goree}(2004)}]{shear_MD}%
  \BibitemOpen
  \bibfield  {author} {\bibinfo {author} {\bibfnamefont {V.}~\bibnamefont {Nosenkol}}\ and\ \bibinfo {author} {\bibfnamefont {J.}~\bibnamefont {Goree}},\ }\href@noop {} {\bibfield  {journal} {\bibinfo  {journal} {Phys. Rev. Lett.}\ }\textbf {\bibinfo {volume} {93}} (\bibinfo {year} {2004})}\BibitemShut {NoStop}%
\bibitem [{\citenamefont {Gupta}\ \emph {et~al.}(2015)\citenamefont {Gupta}, \citenamefont {Ganesh},\ and\ \citenamefont {Joy}}]{Aka}%
  \BibitemOpen
  \bibfield  {author} {\bibinfo {author} {\bibfnamefont {A.}~\bibnamefont {Gupta}}, \bibinfo {author} {\bibfnamefont {R.}~\bibnamefont {Ganesh}},\ and\ \bibinfo {author} {\bibfnamefont {A.}~\bibnamefont {Joy}},\ }\href@noop {} {\bibfield  {journal} {\bibinfo  {journal} {Physics of Plasmas}\ }\textbf {\bibinfo {volume} {22}},\ \bibinfo {eid} {103706} (\bibinfo {year} {2015})}\BibitemShut {NoStop}%
\bibitem [{\citenamefont {Mukherjee}\ \emph {et~al.}(2019{\natexlab{a}})\citenamefont {Mukherjee}, \citenamefont {Gupta},\ and\ \citenamefont {Ganesh}}]{Mukherjee_2019}%
  \BibitemOpen
  \bibfield  {author} {\bibinfo {author} {\bibfnamefont {R.}~\bibnamefont {Mukherjee}}, \bibinfo {author} {\bibfnamefont {A.}~\bibnamefont {Gupta}},\ and\ \bibinfo {author} {\bibfnamefont {R.}~\bibnamefont {Ganesh}},\ }\href {https://doi.org/10.1088/1402-4896/ab1a6a} {\bibfield  {journal} {\bibinfo  {journal} {Physica Scripta}\ }\textbf {\bibinfo {volume} {94}},\ \bibinfo {pages} {115005} (\bibinfo {year} {2019}{\natexlab{a}})}\BibitemShut {NoStop}%
\bibitem [{\citenamefont {Gupta}\ \emph {et~al.}(2019)\citenamefont {Gupta}, \citenamefont {Mukherjee},\ and\ \citenamefont {Ganesh}}]{Gupta_CtPP2019}%
  \BibitemOpen
  \bibfield  {author} {\bibinfo {author} {\bibfnamefont {A.}~\bibnamefont {Gupta}}, \bibinfo {author} {\bibfnamefont {R.}~\bibnamefont {Mukherjee}},\ and\ \bibinfo {author} {\bibfnamefont {R.}~\bibnamefont {Ganesh}},\ }\href@noop {} {\bibfield  {journal} {\bibinfo  {journal} {Contributions to Plasma Physics}\ }\textbf {\bibinfo {volume} {59}},\ \bibinfo {pages} {e201800189} (\bibinfo {year} {2019})}\BibitemShut {NoStop}%
\bibitem [{\citenamefont {Choudhary}(2025)}]{Choudhary_2025}%
  \BibitemOpen
  \bibfield  {author} {\bibinfo {author} {\bibfnamefont {M.}~\bibnamefont {Choudhary}},\ }\href {https://doi.org/10.1017/S0022377824001636} {\bibfield  {journal} {\bibinfo  {journal} {Journal of Plasma Physics}\ }\textbf {\bibinfo {volume} {91}},\ \bibinfo {pages} {E7} (\bibinfo {year} {2025})}\BibitemShut {NoStop}%
\bibitem [{\citenamefont {Gupta}\ and\ \citenamefont {Ganesh}(2018)}]{Gupta_POP2018}%
  \BibitemOpen
  \bibfield  {author} {\bibinfo {author} {\bibfnamefont {A.}~\bibnamefont {Gupta}}\ and\ \bibinfo {author} {\bibfnamefont {R.}~\bibnamefont {Ganesh}},\ }\href@noop {} {\bibfield  {journal} {\bibinfo  {journal} {Physics of Plasmas}\ }\textbf {\bibinfo {volume} {25}},\ \bibinfo {pages} {013705} (\bibinfo {year} {2018})}\BibitemShut {NoStop}%
\bibitem [{\citenamefont {Gupta}\ \emph {et~al.}(2021)\citenamefont {Gupta}, \citenamefont {Mukherjee},\ and\ \citenamefont {Ganesh}}]{guptaviscoelastic}%
  \BibitemOpen
  \bibfield  {author} {\bibinfo {author} {\bibfnamefont {A.}~\bibnamefont {Gupta}}, \bibinfo {author} {\bibfnamefont {R.}~\bibnamefont {Mukherjee}},\ and\ \bibinfo {author} {\bibfnamefont {R.}~\bibnamefont {Ganesh}},\ }in\ \href@noop {} {\emph {\bibinfo {booktitle} {5th Asia Pacific Conference on Plasma Physics}}}\ (\bibinfo {year} {2021})\BibitemShut {NoStop}%
\bibitem [{\citenamefont {Dharodi}\ \emph {et~al.}(2014)\citenamefont {Dharodi}, \citenamefont {Tiwari},\ and\ \citenamefont {Das}}]{dharodi2014}%
  \BibitemOpen
  \bibfield  {author} {\bibinfo {author} {\bibfnamefont {V.~S.}\ \bibnamefont {Dharodi}}, \bibinfo {author} {\bibfnamefont {S.~K.}\ \bibnamefont {Tiwari}},\ and\ \bibinfo {author} {\bibfnamefont {A.}~\bibnamefont {Das}},\ }\href {https://doi.org/10.1063/1.4890582} {\bibfield  {journal} {\bibinfo  {journal} {Physics of Plasmas}\ }\textbf {\bibinfo {volume} {21}},\ \bibinfo {pages} {073705} (\bibinfo {year} {2014})}\BibitemShut {NoStop}%
\bibitem [{\citenamefont {Frigo}\ and\ \citenamefont {Johnson}(2005)}]{frigo2005}%
  \BibitemOpen
  \bibfield  {author} {\bibinfo {author} {\bibfnamefont {M.}~\bibnamefont {Frigo}}\ and\ \bibinfo {author} {\bibfnamefont {S.~G.}\ \bibnamefont {Johnson}},\ }\href@noop {} {\bibfield  {journal} {\bibinfo  {journal} {Proceedings of the IEEE}\ }\textbf {\bibinfo {volume} {93}},\ \bibinfo {pages} {216} (\bibinfo {year} {2005})}\BibitemShut {NoStop}%
\bibitem [{\citenamefont {Mukherjee}\ \emph {et~al.}(2019{\natexlab{b}})\citenamefont {Mukherjee}, \citenamefont {Ganesh},\ and\ \citenamefont {Sen}}]{rupak2019_2}%
  \BibitemOpen
  \bibfield  {author} {\bibinfo {author} {\bibfnamefont {R.}~\bibnamefont {Mukherjee}}, \bibinfo {author} {\bibfnamefont {R.}~\bibnamefont {Ganesh}},\ and\ \bibinfo {author} {\bibfnamefont {A.}~\bibnamefont {Sen}},\ }\href@noop {} {\bibfield  {journal} {\bibinfo  {journal} {Physics of Plasmas}\ }\textbf {\bibinfo {volume} {26}} (\bibinfo {year} {2019}{\natexlab{b}})}\BibitemShut {NoStop}%
\bibitem [{\citenamefont {Mukherjee}(2019)}]{mukherjee2019thesis}%
  \BibitemOpen
  \bibfield  {author} {\bibinfo {author} {\bibfnamefont {R.}~\bibnamefont {Mukherjee}},\ }\emph {\bibinfo {title} {Turbulence, flows and magnetic field generation in plasmas using a magnetohydrodynamic model}},\ \href@noop {} {Ph.D. thesis} (\bibinfo {year} {2019})\BibitemShut {NoStop}%
\bibitem [{\citenamefont {Mukherjee}\ \emph {et~al.}(2019{\natexlab{c}})\citenamefont {Mukherjee}, \citenamefont {Ganesh},\ and\ \citenamefont {Sen}}]{rupak2019_1}%
  \BibitemOpen
  \bibfield  {author} {\bibinfo {author} {\bibfnamefont {R.}~\bibnamefont {Mukherjee}}, \bibinfo {author} {\bibfnamefont {R.}~\bibnamefont {Ganesh}},\ and\ \bibinfo {author} {\bibfnamefont {A.}~\bibnamefont {Sen}},\ }\href@noop {} {\bibfield  {journal} {\bibinfo  {journal} {Physics of Plasmas}\ }\textbf {\bibinfo {volume} {26}} (\bibinfo {year} {2019}{\natexlab{c}})}\BibitemShut {NoStop}%
\bibitem [{\citenamefont {Mukherjee}\ \emph {et~al.}(2018)\citenamefont {Mukherjee}, \citenamefont {Ganesh}, \citenamefont {Saini}, \citenamefont {Maurya}, \citenamefont {Vydyanathan},\ and\ \citenamefont {Sharma}}]{mukherjee2018}%
  \BibitemOpen
  \bibfield  {author} {\bibinfo {author} {\bibfnamefont {R.}~\bibnamefont {Mukherjee}}, \bibinfo {author} {\bibfnamefont {R.}~\bibnamefont {Ganesh}}, \bibinfo {author} {\bibfnamefont {V.}~\bibnamefont {Saini}}, \bibinfo {author} {\bibfnamefont {U.}~\bibnamefont {Maurya}}, \bibinfo {author} {\bibfnamefont {N.}~\bibnamefont {Vydyanathan}},\ and\ \bibinfo {author} {\bibfnamefont {B.}~\bibnamefont {Sharma}},\ }in\ \href@noop {} {\emph {\bibinfo {booktitle} {2018 IEEE 25th International Conference on High Performance Computing Workshops (HiPCW)}}}\ (\bibinfo {organization} {IEEE},\ \bibinfo {year} {2018})\ pp.\ \bibinfo {pages} {46--55}\BibitemShut {NoStop}%
\end{thebibliography}%
\end{document}